\documentclass{article}
\usepackage{graphicx, amssymb, amsthm, amsmath} 
\usepackage[dvipsnames]{xcolor}

\title{On the Ratio Limit Theorem for Lattice Clusters}
\author{Neal Madras  \\ Department of Mathematics and Statistics \\ York University \\ 
4700 Keele Street \\ Toronto, Ontario M3J 1P3, CANADA \\ \tt{madras@yorku.ca}
\\  and 
\\
Johann Peters
\\
44 Sydenham Street \\
Guelph, Ontario N1H 2W4, CANADA \\
\tt{j8peters@uwaterloo.ca}
}

\newcommand{\R}{{\mathbb{R}}}
\newcommand{\Z}{{\mathbb{Z}}}

\newtheorem*{theorem*}{Theorem}
\newtheorem*{remark*}{Remark}
\newtheorem{theorem}{Theorem}
\newtheorem{lemma}[theorem]{Lemma}
\newtheorem{definition}[theorem]{Definition}
\newtheorem{corollary}[theorem]{Corollary}
\newtheorem{proposition}[theorem]{Proposition}
\newtheorem{remark}[theorem]{Remark}

\begin{document}

\maketitle

\begin{abstract}
Many classes of lattice clusters such as animals, trees, and self-avoiding walks have been rigorously proven to obey Ratio Limit Theorems of the form $\lim_{N\rightarrow\infty}c_{N+1}/c_N=\lambda$, where $c_N$ is the number of clusters of size $N$, up to translation, and $\lambda$ is their exponential growth rate.  We simplify the required conditions for the Ratio Limit Theorem of \cite{Ma99} (Madras, 1999)  by showing that one of the conditions follows from the others.  This allows us to prove the Ratio Limit Theorem for some classes where that condition is not easy to check.  We also establish embeddability of graphs (homeomorphism types) in the hypercubic lattice and prove their Ratio Limit Theorem. Finally, we consider the number of $N$-site lattice animals with at most $g(N)$
branch points, where $g(N)$ is $o(N)$, and show ($i$) these have the same exponential growth rate as self-avoiding walks, and ($ii$) their Ratio Limit Theorem does not hold. 
\end{abstract}



\section{Introduction}
   \label{sec:intro}
This paper concerns certain asymptotic enumeration properties of various classes of lattice ``clusters,''
including 
self-avoiding walks, self-avoiding polygons, lattice trees, and 
lattice animals.  Our treatment  also covers important subclasses of these classes, as 
well as more unusual objects such as unions of three-dimensional lattice animals that are
topologically entangled (see Section \ref{sec:applic}).
Precise definitions will be given in Section \ref{sec:defs}.
Among other contexts, these arise as discrete models of large polymer molecules:  
self-avoiding walks and polygons for
linear polymers, and trees and animals for branched polymers (e.g.\ \cite{deG,JvR,Van}).
They also describe connected homogeneous regions in percolation, Ising-type models, and other random lattice models
(e.g.\ \cite{Gri}).

We shall use the generic term ``clusters'' to refer to the objects in any such model, and 
write $C_N ^*$ to denote the set of clusters of size $N$ modulo translation.  Typically, it is 
known rigorously that the number of clusters of size $N$ grows exponentially in $N$, in the 
sense that the sequence $|C_N^*|^{1/N}$ converges to a  finite limit $\lambda$
called the \emph{growth constant}:  
\begin{equation} 
   \label{eq.growthconstdef}
   \lambda \;=\;  \lim_{N\rightarrow\infty}|C_N^*|^{1/N}.
\end{equation}
It is generally believed in each model that $|C_N^*|$ behaves asymptotically as 
$AN^{-\theta}\lambda^N$ for some constants $A$ and $\theta$, but such results are mostly 
beyond the reach of current rigorous mathematics.  Instead, we shall mainly be concerned with a 
mild refinement of Equation (\ref{eq.growthconstdef}), namely the \emph{ratio limit property}
\begin{equation}
     \label{eq.ratiolim}
     \lim_{N\rightarrow\infty} \frac{|C_{N+1}^*|}{|C_N^*|} \;=\; \lambda.
\end{equation}
The challenge, of course, is to prove that the limit of the ratios exists; if it exists, then its value must
be $\lambda$.

Kesten \cite{K63} proved the ratio limit property for self-avoiding walks in the 
hypercubic lattice $\mathbb{Z}^d$ in 1963.  
Actually, for technical reasons, he only proved the convergence of $w_{N+2}/w_N$, where 
$w_k$ is the number of $k$-step self-avoiding walks up to translation; the convergence 
of $w_{N+1}/w_N$ remains unproved in $\mathbb{Z}^d$ for $2\leq d\leq 4$.  
For $d\geq 5$, the convergence of $w_{N+1}/w_N$ follows from the stronger 1992 theorem that $w_N/\lambda^N$
converges to a nonzero constant \cite{HS}, a fact that is believed to be false for $d=2,3,4$.
In Remark \ref{rem-Cndef} 
of Section \ref{sec:defs}, we explain how we accommodate ratios such as $w_{N+2}/w_N$ in our framework.  

 The first part of Kesten's proof in \cite{K63} is a ``pattern theorem,'' which says roughly 
that any local configuration that can possibly occur several times on a 
long self-avoiding walk must in fact occur many times on almost all self-avoiding walks.  
Then he used the pattern theorem to prove the ratio limit property.  The ratio limit property 
for lattice trees and lattice animals was proved in \cite{Ma99}.  A pattern 
theorem was also the first step in \cite{Ma99}:  the derivation of the ratio limit theorem from 
the pattern theorem was essentially the same as Kesten's, but the pattern theorem itself required a 
completely different proof.  Indeed, the proof of the pattern theorem for trees and animals 
cannot readily be adapted for self-avoiding walks
(except for $d=2$; see \cite{JS07}), and vice versa.
The proof of \cite{Ma99} also applies to sums of weighted clusters; see Section \ref{sec:defs}
for more details.  

In deducing the ratio limit theorem from the pattern theorem, one condition that needs to 
be checked is that $\liminf_{N\rightarrow\infty}|C_{N+1}^*|/|C_N^*|\,>\,0$, i.e.\ that 
there is a positive constant $\Upsilon$ such that 
\begin{equation}
   \label{eq.upsilonC}
    |C_{N+1}^*|\,\geq \,\Upsilon \,|C_N^*| \hspace{5mm} \hbox{for all sufficiently large $N$.}  
\end{equation}
This is fairly easy to do in many cases,
e.g.\ by adding an edge or two to the part of the cluster 
with largest $x_1$ coordinate (see Proposition 3.5 of \cite{Ma99} or Lemma 7.3.3 of \cite{MS}
or Lemma \ref{lem.NvsN+2} below).  
But the proof is less straightforward in some other cases, such as 
endless SAWs and totally concave polyominoes (see Section \ref{sec:applic}).
The condition (\ref{eq.upsilonC}) was included as a separate assumption in Theorem 2.2 of \cite{Ma99}
for deducing the ratio limit theorem from the pattern theorem for general clusters.
A main contribution of the present paper is to prove that this condition does not 
need to be checked separately, because it actually follows from the other hypotheses of the 
ratio limit theorem.  This is described and proved in Section \ref{sec:trick}. 
Then, in Section \ref{sec:applic}, we take advantage of this observation to deduce the ratio limit theorem in some
cases where the pattern theorem is known but the condition of Equation (\ref{eq.upsilonC})
is not easy to verify directly. 


In Section~\ref{sec:fixedhomeo} we consider the families of lattice animals which consist of all lattice animals with a fixed homeomorphism type (informally, all lattice embeddings of a fixed abstract graph). Soteros, Sumners, and Whittington~\cite{SSW92} proved the existence of the connective constant as well as a pattern theorem in the three dimensional case.  We extend those results to any dimension, and supply a ratio limit theorem. We also determine exactly when a homeomorphism type is embeddable in the hypercubic lattice with an odd number of sites. 
Section \ref{sec:common} provides a technical lemma that we use in the proof of the ratio limit property.

Finally, in Section \ref{sec-oNbranches}  we present a surprising example in which the ratio limit property \emph{is false}.
In this example, a cluster is a lattice animal with $N$ sites and $o(N)$ branch points.
(A \emph{branch point} of a lattice animal is a site whose degree within the animal is more than 2.)
More precisely, for a given nondecreasing  function $g$ such that 
$\lim_{N\rightarrow\infty}g(N)=+\infty$
and $\lim_{N\rightarrow\infty}g(N)/N=0$, we
let $B_N^*$ be the set of lattice animals (modulo translation) with $N$ sites and at most $g(N)$ branch points.   We prove 
that the growth constant of $B_N^*$ exists and is the same as that of self-avoiding walks
(Theorem \ref{thm-oNmu}),
but that the sequence of ratios $|B_{N+1}^*|/|B_N^*|$ 
\textit{does not converge} as $N$ tends to infinity (Theorem \ref{thm-RLTfail}).

\subsection{Other related work}
    \label{subsec-intro}

Gaunt \emph{et al.} \cite{Ga84} defined $a(N,c;n_3,n_4,\cdots,n_{2d})$ to be the number of bond animals with~$N$ bonds, $c$ independent cycles, and~$n_i$ sites of degree~$i$ for~$3\le i\le2d$. 
They proved that for any fixed $c$ and $n_i$'s, $\lim_{N\to\infty}\sqrt[N]{a(N,c;n_3,\cdots,n_{2d})}$ exists and equals the growth constant for SAWs, which we shall call $\mu$. 
At the end of Section~\ref{sec:fixedhomeo} we apply our methods to prove ratio limits for $a(N,c;n_3,n_4,\cdots,n_{2d})$ and any other quantity that is the sum of finitely many homeomorphism types. 

A more restricted class of clusters is the set of \emph{uniform} animals, in which 
each branch has the same number of steps. Soteros \cite{So92} proved that the 
number of uniform animals in the square of cubic lattice of fixed homeomorphism type has growth constant $\mu$.  We believe that a ratio limit property holds for such a class, although 
a full proof would take some additional effort beyond the contents of the present paper.
Lattice animals of fixed homeomorphism type have also been analyzed by Duplantier \cite{Du89} using nonrigorous theoretical methods, and on spread-out lattices above four dimensions by 
Holmes \emph{et al.} \cite{Ho04} using the lace expansion.

We are not aware of previous rigorous treatment of lattice animals with $N$ sites and $o(N)$ branch points.  From the perspective of  
of polymers, these objects can serve as models of lightly cross-linked
polymer networks, obtained from many long linear polymers that attach to one another at a relatively
small number of random points.  Such networks are responsible for rubber-like elasticity
(e.g., Chapter XI of \cite{Flo}; Chapter 4 of \cite{Tre}).  For example, Flory \cite{Flo} describes conventional vulcanization as typically having one cross-link per 50 to 100 monomers.
De Gennes (Section V.2.7 of \cite{deG}) estimates that in vulcanized rubber, each chain of $N$ monomers is likely to have $\sqrt{N}$ cross-links.

Our result Theorem \ref{thm-oNmu} on the growth constant of $B_N^*$ removes a gap that has long existed in the literature. 
Lipson and Whittington \cite{LW83} proved that the growth constant of lattice trees in Hyp$_d$ with $o(N/\log N)$ branch points converges to $\mu$, the growth constant for SAWs. They also argued (without rigorous proof) that the limit would be greater than $\mu$ if the number of branch points increased linearly.  
Related to this claim, Proposition 5.1 of \cite{Ma23} proved that the growth constant of a subset 
of trees called combs is strictly greater than $\mu$.  (A comb is tree in 
which every branch point lies in a single path of the tree.)  Indeed, the argument of \cite{Ma23} shows that for any small positive $\delta$, the growth constant of combs with $\lfloor \delta N\rfloor$ branch points is strictly greater than $\mu$.  
Combining this with our Theorem \ref{thm-oNmu} shows the following in the hypercubic lattice:
\textit{Let $A^o[N,\leq g(N)]$
be the collection of lattice animals (modulo translation) with $N$ sites and at most $g(N)$ branch points.
Then the growth constant of $A^o[N,\leq g(N)]$ equals $\mu$ if $g(N)/N$ converges to 0, but is 
strictly greater than $\mu$ if $g(N)/N$ is bounded away from 0.}

\section{Definitions and Summary of Previous Results}
   \label{sec:defs}
For a positive integer $m$, we write $[m]$ to denote the set $\{1,2,\ldots,m\}$. 

We usually write a vector or point of $\mathbb{R}^d$ as $\vec{x}=(x_1,\ldots,x_d)$, 
with $\vec{0}$ denoting the origin.
The standard basis vectors are denoted $\vec{e}_1, \ldots, \vec{e}_d$, and we denote the all-ones vector as $\vec{e}=\sum_{i=1}^d\vec{e}_i$.
 A point $(x_1, \cdots,x_d)\in\R^d$ is said to be lexicographically greater than another point
$(y_1, \cdots, y_d)$ if there is an index $i\in[d]$ such that $x_i> y_i$ and $x_j=y_j$ for all $j<i$. 


A \textit{graph} $(V,E)$ consists of a collection of vertices $V$ together with a collection of edges $E$, both either finite or countably infinite. 
Each edge $e\in E$ is identified with a pair of vertices $u$ and $v$, called its endpoints, 
and is written $e=\{u,v\}=\{v,u\}$.  A \textit{multigraph} generalizes the definition of a graph to 
allow multiple edges (more than one edge identified with the same pair of vertices) and loops
(an edge of the form $\{u,u\}$).  A graph has no loops and no multiple edges.

The following definitions are taken from~\cite{Ma99} unless otherwise stated, and we refer the reader there for examples. 

A $d$-dimensional lattice~$L$ is a graph for which the vertices~$S(L)\subset \R^d$ are referred to as sites and the edges~$B(L)$ as bonds, satisfying a periodicity assumption described below. 
For subsets (not necessarily subgraphs) $G\subset L$, we will use the notation~$S(G)$ and~$B(G)$ for the sites and bonds that~$G$ contains, respectively. 
A bond whose endpoints are the sites $u$ and $v$ is denoted $\{u,v\}$.
We will only consider lattices that are ``locally finite" in the sense that every site is of finite degree and that every bounded subset of~$\R^d$ contains finitely many sites.

We shall frequently be working with the $d$-dimensional hypercubic lattice, 
denoted $\text{Hyp}_d$, whose sites are the integer
points $\mathbb{Z}^d$ and whose bonds join pairs of sites whose Euclidean distance from each other is 1.  

For subsets $G\subseteq L$ and $\vec{x}\in\R^d$, the translation of $G$ by $\vec{x}$ consists of the sites 
$\{\vec{u}+\vec{x}:\vec{u}\in S(G)\}$ and the bonds $\{\{\vec{u}+\vec{x}, \vec{v}+\vec{x}\}:\{\vec{u},\vec{v}\}\in B(G)\}$. We then define $S^*$ to be the group (under vector addition) of $\vec{x}\in\R^d$ such that $L+\vec{x}=L$. Our final requirement for lattices is $S^*\cong\Z^k$ for some $k\in [d]$.
(Frequently $S^*=S(L)$, but not always, e.g.\ for the hexagonal lattice (where $k=d=2)$ or for ``slabs'' such as $([0,m]\times \mathbb{R}^{d-1})\cap \text{Hyp}_d$ (where $k=d-1)$.  In general, by local finiteness, 
there is a finite set of sites $\vec{a}_1,\ldots,\vec{a}_J$ (with $\vec{a}_1=\vec{0}$, without loss of generality) such that 
$S^*+\vec{a}_1,S^*+\vec{a}_2,\ldots,S^*+\vec{a}_J$ is a partition of $S(L)$.  See \cite{Ma99} for details.)

There were five Cluster Axioms defined in \cite{Ma99}, but we shall not need all of them.
We begin with a slightly stronger version of Cluster Axiom 1 than appears in~\cite{Ma99}. 
Specifically, the last sentence in the following formulation did not appear in~\cite{Ma99}. 
Because of this difference, we write (CA1$'$) instead of (CA1), and similarly for other axioms.
It is not hard to see that (CA1$'$) holds for all the examples given in \cite{Ma99}.
\begin{verse}
    (CA1$'$): A cluster is a finite subgraph of $L$. A family of clusters $\{C_N\}_{N=1}^\infty$ is a pairwise disjoint collection of sets, with $C_N$ being
    a translation-invariant set of clusters of size~$N$. Also, there must exist positive constants $\Delta_1$ and  $\Delta_2$ so that for all $G\in C_N$ we have $\Delta_1N\leq |S(G)|\leq \Delta_2N$. 
\end{verse}
The group $S^*$ acts on each $C_N$ by translation.
We also specify sets of clusters $C_N^*\subset C_N$ 
such that $C_N^*$ contains exactly one translation of each cluster in $C_N$.  For $\text{Hyp}_d$, we can let $C_N^*$ be the set of clusters in $C_N$ whose lexicographically least site is the origin.  
(When $S^*\neq S(L)$, we can require that 
the lexicographically smallest site is in 
$\{\vec{a}_1,\ldots,\vec{a}_J\}$.)

For any connected graph in a graph of maximum degree $D$, we have 
$|S(G)|-1 \,\leq\,|B(G)|\,\leq\, \frac{D}{2}\,|S(G)|$, and hence the content of (CA1$'$) would be the 
same if we replaced $|S(G)|$ by $|B(G)|$ in the final sentence (except for the trivial case $N=1$,
which will not trouble us).


Before continuing with our general discussion, it is useful to define some important sets of clusters
in a lattice $L$.
\begin{itemize}
    \item A finite connected subgraph of $L$ is called a (lattice) bond animal.  We could define $C_N$ to be the set of bond animals with $N$ bonds, or alternatively with $N$ sites.
    \item A connected induced subgraph of $L$ is called a (lattice) site animal.  (A graph $G$ is said to be induced if $B(G)$ includes every bond that has both endpoints in $S(G)$. Thus $S(G)$ determines $G$.)  
    The term ``lattice animal'' usually refers to the more commonly discussed bond animals.
    One can also, for example, identify site animals in the square lattice with polyominoes,
    which are connected unions of unit square faces of the lattice, where connectivity is 
    determined by two squares sharing an edge.  We could define $C_N$ to be the set of site animals with $N$ sites (in the square lattice, these are equivalent to polyominoes of area $N$).
    \item A bond animal with no cycles is called a lattice tree.  We could define $C_N$ to be the 
    set of lattice trees with $N$ sites.
    \item A bond animal in which every vertex has degree two is called a self-avoiding polygon (SAP).  We could define $C_N$ to the set of SAPs with $N$ bonds.  In a bipartite lattice such as $\text{Hyp}_d$, every SAP has an even number of bonds, and by convention the growth constant of SAPs is understood to be the limit of $|C_N^*|^{1/N}$ through the subsequence of even $N$.
    At times, it can be convenient to define $C_N$ to be the set of SAPs with $2N$ bonds.  
    \item A path subgraph of $L$ is also called a self-avoiding walk (SAW). Viewed as a cluster, every $N$-step SAW has a unique representation as a sequence of sites $(\omega(0), \cdots, \omega(N))$ with $\omega(0)$ lexicographically less than $\omega(N)$ and $\omega(i)$ adjacent to $\omega(i+1)$ for each $i$. The $i$-th coordinate of the site $\omega(k)$ is denoted $\omega_i(k)$.  It is traditional, and often convenient, to view each path subgraph as corresponding to two oriented SAWs.  Accordingly, we use the notation $w_N$ to denote the number of $N$-step SAWs with $\omega(0)=0$, whether or not $\omega(N)$ is lexicographically larger than the origin.
    \item A SAW $(\omega(0), \cdots, \omega(N))$ that satisfies $\omega_1(0)<\omega_1(k)\le\omega_1(N)$ for all $k\in [N]$ is called a bridge. 
\end{itemize}

\begin{definition}
   \label{def-mu}
On a given lattice, we write $\mu$ to denote the growth constant of self-avoiding walks, 
i.e. $\mu=\lim_{N\rightarrow\infty}(w_N)^{1/N}$.
\end{definition}

It is known that the families of SAWs, SAPs, and bridges on a given lattice all have same growth constant $\mu$ (e.g.\ see \cite{MS}), which is strictly less than the growth constant of lattice trees (e.g.\ by the Pattern Theorem \ref{thm-patt1} below). 
It will often be understood which lattice we are considering, in which case we won't specify it. 

\begin{remark}
   \label{rem-Cndef}
The definition of the size of a cluster is intentionally vague in (CA1$\,'$).  
When dealing with SAPs on Hyp$_d$, for example, it can be convenient to take $C_N$ to be the set of SAPs with $2N$ steps, since this makes $C_N$ nonempty for $N\geq 2$.  In this case, however, the 
growth constant $\lambda=\lim_{N\rightarrow\infty}|C_N^*|^{1/N}$ would be $\mu^2$ rather than $\mu$.  
Also recall from Section \ref{sec:intro}
Kesten's result for SAWs in Hyp$_d$  that $w_{N+2}/w_N$ converges to $\mu^2$.
To discuss this in our framework, we can take $C_N$ to be the set of $(2N)$-step SAWs
(alternatively, the set of $(2N+1)$-step SAWs).  For clusters defined this way, 
the growth constant $\lambda$ is $\mu^2$, and the general ratio limit property (\ref{eq.ratiolim}) is exactly Kesten's result.
\end{remark}

\medskip

In Sections~\ref{sec:trick} and \ref{sec:common} we will consider weight functions 
\[
wt:\bigcup_{N\geq1}C_N\mapsto(0,\infty)\text{, such that } wt(G+\vec{x})=wt(G)\text{ for all } G,\vec{x}. 
\]
Elsewhere though, we only consider the unweighted case in which $wt \equiv 1$. 
In general, we want to know that small changes in a cluster will only change the weight within a bounded factor.  This is the point of the second Cluster Axiom.
\begin{verse}
    (CA2):   For each $m$, there is a positive $\gamma_m$ such that 
    \[     \frac{1}{\gamma_m}\,wt(G_1) \;\leq \; wt(G_2) \;\leq \;  \gamma_m\,wt(G_1)
\]
whenever $G_1$ and $G_2$ differ by at most $m$ sites and bonds.
\\
\end{verse}
See \cite{Ma99} for examples of weights satisfying (CA2); these include percolation cluster 
probabilities and the Boltzmann weight of a lattice polymer with short-range self-interactions.

We next define the weighted sums 
\[
\mathcal{G}_N=\sum_{G\in C_N^*}wt(G),
\]
Naturally, $\mathcal{G}_N=|C_N^*|$ in the unweighted case. 
The asymptotic behaviour of these sums determines the clusters' \emph{growth constant},
as defined in the third Cluster Axiom.
\begin{verse}
    (CA3): The growth constant $\displaystyle\lambda\triangleq \lim_{N\to\infty}(\mathcal{G}_N)^{1/N}$ exists and is finite. 
\end{verse}

A pattern~$P=(P_1,P_2)$ is a pair of finite and disjoint subsets~$P_1,P_2\subset L$ for which~$P_1$ is nonempty. See Figure \ref{fig-patternex1} for an example.
The translation of~$P$ by~$\vec{x}$ is the pair~$P+\vec{x}=(P_1+\vec{x}, P_2+\vec{x})$, and~$P+\vec{x}$ is called a translate of~$P$. 
We say that a cluster~$G$ contains the pattern~$P$ if~$P_1\subset G$ and~$P_2\cap G=\emptyset$.  (Thus the elements of $P_1$ are required and those of $P_2$ are forbidden.)

\setlength{\unitlength}{1.2mm}
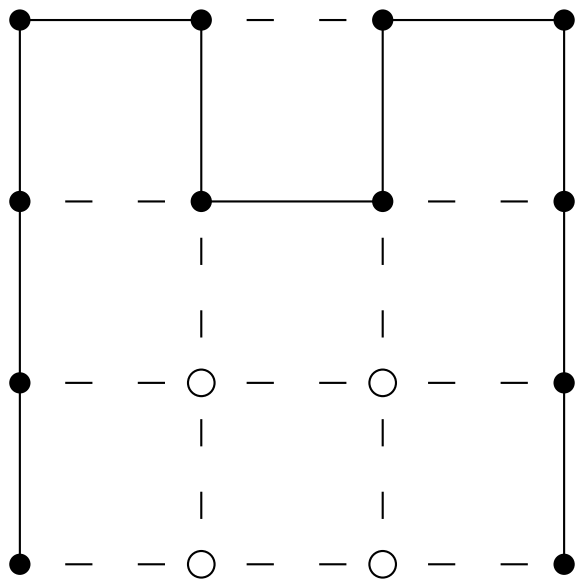
\begin{figure}[h]
\begin{center}
\begin{picture}(30,33)
\put(0,0){\line(0,1){30}}
\put(30,0){\line(0,1){30}}
\put(0,30){\line(1,0){10}}
\put(10,20){\line(1,0){10}}
\put(10,20){\line(0,1){10}}
\put(20,20){\line(0,1){10}}
\put(20,30){\line(1,0){10}}
\multiput(0,0)(30,0){2}{\circle*{1.2}}
\multiput(0,10)(30,0){2}{\circle*{1.2}}
\multiput(0,20)(10,0){4}{\circle*{1.2}}
\multiput(0,30)(10,0){4}{\circle*{1.2}}
\multiput(10,0)(10,0){2}{\circle{1.5}}
\multiput(10,10)(10,0){2}{\circle{1.5}}
\multiput(12.5,30)(4,0){2}{\line(1,0){1.5}}
\multiput(2.5,20)(4,0){2}{\line(1,0){1.5}}
\multiput(22.5,20)(4,0){2}{\line(1,0){1.5}}
\multiput(2.5,10)(4,0){2}{\line(1,0){1.5}}
\multiput(12.5,10)(4,0){2}{\line(1,0){1.5}}
\multiput(22.5,10)(4,0){2}{\line(1,0){1.5}}
\multiput(2.5,0)(4,0){2}{\line(1,0){1.5}}
\multiput(12.5,0)(4,0){2}{\line(1,0){1.5}}
\multiput(22.5,0)(4,0){2}{\line(1,0){1.5}}
\multiput(10,2.5)(0,4){2}{\line(0,1){1.5}}
\multiput(20,2.5)(0,4){2}{\line(0,1){1.5}}
\multiput(10,12.5)(0,4){2}{\line(0,1){1.5}}
\multiput(20,12.5)(0,4){2}{\line(0,1){1.5}}
\end{picture}
\end{center}
\caption{\label{fig-patternex1} A proper pattern $P=(P_1,P_2)$ for SAWs in $\mathbb{Z}^2$.  The solid dots and 
lines comprise $P_1$, while the open circles and dashed lines comprise $P_2$.  This also gives a 
proper pattern for SAWs in $\mathbb{Z}^d$ with $d\geq 3$, if we consider the figure as representing
points in the plane $x_3=x_4=\ldots=x_d=0$.}
\end{figure}

For a pattern $P$ and a cluster $G$, we define $\tau_P(G)=\{\vec{x}\in \mathbb{R}^d:G\text{ contains }P+\vec{x}\}$,
which enumerates the occurrences of $P$ in $G$.  We say that the pattern $P$ is \textit{proper} if
for every integer $m$ there is a cluster $G$ such that $|\tau_P(G)|>m$.  
For lattice trees and lattice animals, a pattern $P$ is proper when there are infinitely many 
values~$n$ so that~$P$ is contained in some cluster of size~$n$.  In contrast, for self-avoiding walks, 
it turns out that $P$ is proper if and only if $|\tau_P(G)|\geq 3$ for some 
self-avoiding walk $G$ \cite{HW}.

For each pattern $P$ we define $\mathcal{G}_N[\leq m,P]$ to be the weighted sum of clusters $G$ in $C_N^*$ that satisfy $|\tau_P(G)|\leq m$. 

\medskip




To state the Pattern Theorem for Lattice Clusters, we introduce the following definition.

\begin{definition}
    \label{def-common}
Consider a collection of clusters with growth constant $\lambda$.  
We say that a pattern $P=(P_1,P_2)$ is \textit{common} for these clusters if there
exists an $\varepsilon>0$ such that 
\[    \limsup_{N\rightarrow\infty}\left(\mathcal{G}_N[{\leq} \varepsilon N,P]\right)^{1/N}  \;< \;  \lambda\,.
\]
\end{definition}
\noindent
Informally, almost every cluster contains many occurrences of the pattern $P$ if $P$ is common.

The following theorem has been proved for lattices that satisfy the conditions described at the 
beginning of this section.
%
\begin{theorem}[The Pattern Theorem]
\label{thm-patt1}
Every proper pattern is common in the following cases:
\\
(a) lattice animals (site and bond) and lattice trees  
in the general lattices described at the beginning of this section, with weight functions
satisfying (CA2); 
\\
(b) self-avoiding walks and self-avoiding polygons in hypercubic lattices with a constant weight function; and
\\
(c)  self-avoiding walks and self-avoiding polygons in the square lattice Hyp$_2$ with weight functions satisfying (CA2).
\end{theorem}

The Pattern Theorem was originally proved by Kesten (Theorem 1 in \cite{K63}) for self-avoiding walks, and 
hence for self-avoiding polygons (being a subset of SAWS having the same growth constant).  
Part (a) was proved in \cite{Ma99} (Theorem 2.1), and part (c) in \cite{JS07}.

It is important to note that Theorem~\ref{thm-patt1}
does not directly imply that every proper pattern is common for sub-classes of lattice animals or lattice trees or self-avoiding walks, \textit{unless} the subclass has the same growth constant as the whole class.  For example, as we shall
describe in subsection~\ref{sec:applic},  endless self-avoiding walks
are a subclass of SAWs that have the same growth constant
as all SAWs, and hence every proper pattern is automatically  common for endless SAWs.
In contrast, as we describe in Section \ref{sec:fixedhomeo},
the growth constant of the subclass of all animals that are homeomorphic to a given graph is smaller than that of
all animals (in fact, it equals the growth constant 
of SAWs), and hence we must do additional work to show
that proper patterns are common for this subclass.

\medskip

We now state the fifth Cluster Axiom. The inclusion of hypothesis (v) is a mild strengthening of the axiom from
\cite{Ma99}, but eliminates a technical difficulty. It is so mild that every example given in~\cite{Ma99} also satisfies (CA5$'$).\footnote{To verify this, it suffices in the proof of Proposition 3.4 of \cite{Ma99} to choose $D$ large enough to include a site lexicographically smaller than $x^{(0)}$ and $x^{(1)}$.}             
If $\zeta$ denotes one of $U$ or $V$, then $\hat{\zeta}$ denotes the other. 
To describe the result of changing an occurrence of a $U$ in $G$ to a $V$ (and vice versa), we introduce the notation $G[\zeta+\vec{x}\mapsto\hat{\zeta}+\vec{x}]$, which will be useful in Section~\ref{sec:trick}. 
The symbol~$\widehat{G}_x$ was used in \cite{Ma99} in place of $G[\zeta+\vec{x}\mapsto\hat{\zeta}+\vec{x}]$.

\begin{verse}
    (CA5$'$): There exist common proper patterns $U$ and $V$ and a constant $\theta>0$ so that $U_1\cup U_2=V_1\cup V_2$  and hypotheses (i)--(v) are satisfied whenever $\zeta\in\{U,V\}$ and $G$ is a cluster that contains $\zeta+\vec{x}$. 
    \begin{itemize}
        \item[(i)] $[G\setminus(\zeta_1+\vec{x})]\cup(\hat{\zeta}+\vec{x})$ is also a cluster, which we shall denote $G[\zeta+\vec{x}\mapsto\hat{\zeta}+\vec{x}]$ (and we shall write as $\widehat{G}$ in the lines below); 
        \item[(ii)] $|\tau_\zeta(\widehat{G})|=|\tau_\zeta(G)| - 1$ and $|\tau_{\widehat{\zeta}}(\widehat{G})|=|\tau_{\hat{\zeta}}(G)| + 1$;
        \item[(iii)] if $G\in C_N$ contains $U+\vec{x}$, then $\widehat{G}\in C_{N+1}$;
        \item[(iv)] if $G\in C_N$ contains $U+\vec{x}$, then $wt(\widehat{G})=\theta\, wt(G)$; and
        \item[(v)] the lexicographically least site of $G$ coincides with that of $\widehat{G}$. 
    \end{itemize}
\end{verse}
It is clear from (CA5$'$)(i) that for all clusters $G$ and $\vec{x}\in\tau_\zeta(G)$, we have 
$\widehat{G}[\hat\zeta+\vec{x}\mapsto\zeta+\vec{x}]=G$. 

For example, the proper patterns $U$ and $V$ in Figure \ref{fig-patternUVtree} are common for 
bond animals by Theorem \ref{thm-patt1}(a), and satisfy (CA5$'$) if each class of clusters $C_N$ is 
the set of bond animals with $N$ sites (or with $N$ bonds).  
The preceding sentence also applies to lattice trees or site animals.
As another example, the proper patterns $U$ and $V$ in Figure \ref{fig-patternUVsaw} are common for 
SAWs by Theorem \ref{thm-patt1}(b), and satisfy (CA5$'$) if each class of clusters $C_N$ is the 
set of $2N$-step SAWs (or if each $C_N$ is the set of $(2N+1)$-step SAWS; recall Remark \ref{rem-Cndef}).

\medskip

\setlength{\unitlength}{0.8mm}
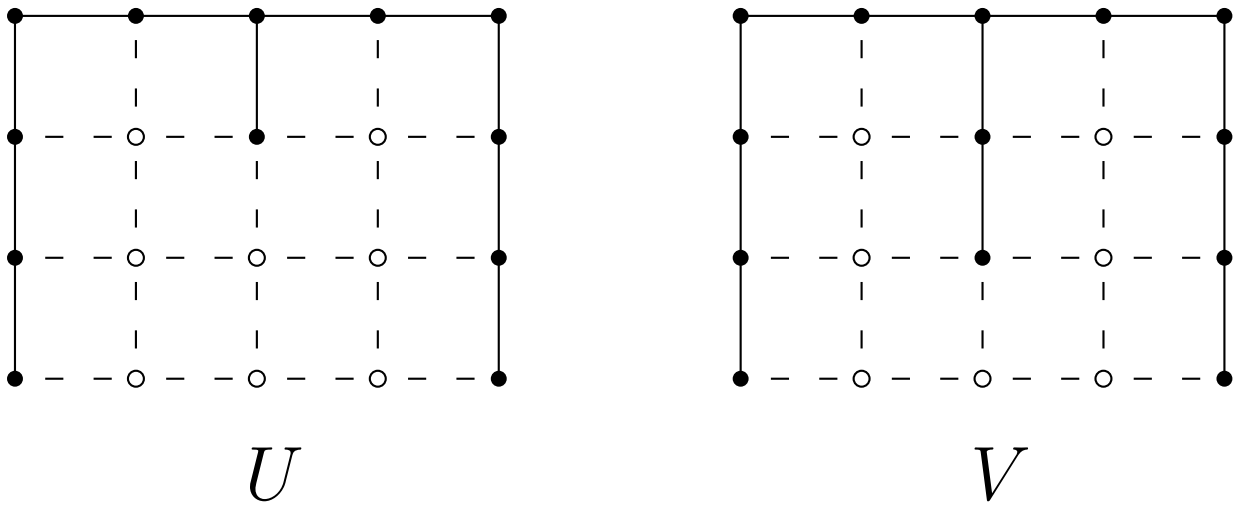
\begin{figure}[h]
\begin{center}
\begin{picture}(100,43)
\put(0,10){
\begin{picture}(40,33)
\put(0,0){\line(0,1){30}}
\put(40,0){\line(0,1){30}}
\put(0,30){\line(1,0){40}}
\put(20,20){\line(0,1){10}}
\multiput(0,0)(40,0){2}{\circle*{1.2}}
\multiput(0,10)(40,0){2}{\circle*{1.2}}
\multiput(0,20)(20,0){3}{\circle*{1.2}}
\multiput(0,30)(10,0){5}{\circle*{1.2}}
\multiput(10,0)(10,0){3}{\circle{1.5}}
\multiput(10,10)(10,0){3}{\circle{1.5}}
\multiput(10,20)(20,0){2}{\circle{1.5}}
\multiput(12.5,20)(4,0){2}{\line(1,0){1.5}}
\multiput(2.5,20)(4,0){2}{\line(1,0){1.5}}
\multiput(22.5,20)(4,0){2}{\line(1,0){1.5}}
\multiput(32.5,20)(4,0){2}{\line(1,0){1.5}}
\multiput(2.5,10)(4,0){2}{\line(1,0){1.5}}
\multiput(12.5,10)(4,0){2}{\line(1,0){1.5}}
\multiput(22.5,10)(4,0){2}{\line(1,0){1.5}}
\multiput(32.5,10)(4,0){2}{\line(1,0){1.5}}
\multiput(2.5,0)(4,0){2}{\line(1,0){1.5}}
\multiput(12.5,0)(4,0){2}{\line(1,0){1.5}}
\multiput(22.5,0)(4,0){2}{\line(1,0){1.5}}
\multiput(32.5,0)(4,0){2}{\line(1,0){1.5}}
\multiput(10,2.5)(0,4){2}{\line(0,1){1.5}}
\multiput(20,2.5)(0,4){2}{\line(0,1){1.5}}
\multiput(10,12.5)(0,4){2}{\line(0,1){1.5}}
\multiput(20,12.5)(0,4){2}{\line(0,1){1.5}}
\multiput(10,22.5)(0,4){2}{\line(0,1){1.5}}
\multiput(30,22.5)(0,4){2}{\line(0,1){1.5}}
\multiput(30,12.5)(0,4){2}{\line(0,1){1.5}}
\multiput(30,2.5)(0,4){2}{\line(0,1){1.5}}
\put(19,-10){\Large $U$}
\end{picture}
}
\put(60,10){
\begin{picture}(40,33)
\put(0,0){\line(0,1){30}}
\put(40,0){\line(0,1){30}}
\put(0,30){\line(1,0){40}}
\put(20,10){\line(0,1){20}}
\multiput(0,0)(40,0){2}{\circle*{1.2}}
\multiput(0,10)(20,0){3}{\circle*{1.2}}
\multiput(0,20)(20,0){3}{\circle*{1.2}}
\multiput(0,30)(10,0){5}{\circle*{1.2}}
\multiput(10,0)(10,0){3}{\circle{1.5}}
\multiput(10,10)(20,0){2}{\circle{1.5}}
\multiput(10,20)(20,0){2}{\circle{1.5}}
\multiput(12.5,20)(4,0){2}{\line(1,0){1.5}}
\multiput(2.5,20)(4,0){2}{\line(1,0){1.5}}
\multiput(22.5,20)(4,0){2}{\line(1,0){1.5}}
\multiput(32.5,20)(4,0){2}{\line(1,0){1.5}}
\multiput(2.5,10)(4,0){2}{\line(1,0){1.5}}
\multiput(12.5,10)(4,0){2}{\line(1,0){1.5}}
\multiput(22.5,10)(4,0){2}{\line(1,0){1.5}}
\multiput(32.5,10)(4,0){2}{\line(1,0){1.5}}
\multiput(2.5,0)(4,0){2}{\line(1,0){1.5}}
\multiput(12.5,0)(4,0){2}{\line(1,0){1.5}}
\multiput(22.5,0)(4,0){2}{\line(1,0){1.5}}
\multiput(32.5,0)(4,0){2}{\line(1,0){1.5}}
\multiput(10,2.5)(0,4){2}{\line(0,1){1.5}}
\multiput(20,2.5)(0,4){2}{\line(0,1){1.5}}
\multiput(10,12.5)(0,4){2}{\line(0,1){1.5}}
\multiput(10,22.5)(0,4){2}{\line(0,1){1.5}}
\multiput(30,22.5)(0,4){2}{\line(0,1){1.5}}
\multiput(30,12.5)(0,4){2}{\line(0,1){1.5}}
\multiput(30,2.5)(0,4){2}{\line(0,1){1.5}}
\put(19,-10){\Large $V$}
\end{picture}
}

\end{picture}
\end{center}
\caption{\label{fig-patternUVtree} 
An example  of patterns $U$ and $V$  satisfying (CA5$'$) for lattice animals (site and bond) and trees in Hyp$_d$, drawn using the conventions of Figure \ref{fig-patternex1}.}
\end{figure}

\setlength{\unitlength}{0.8mm}
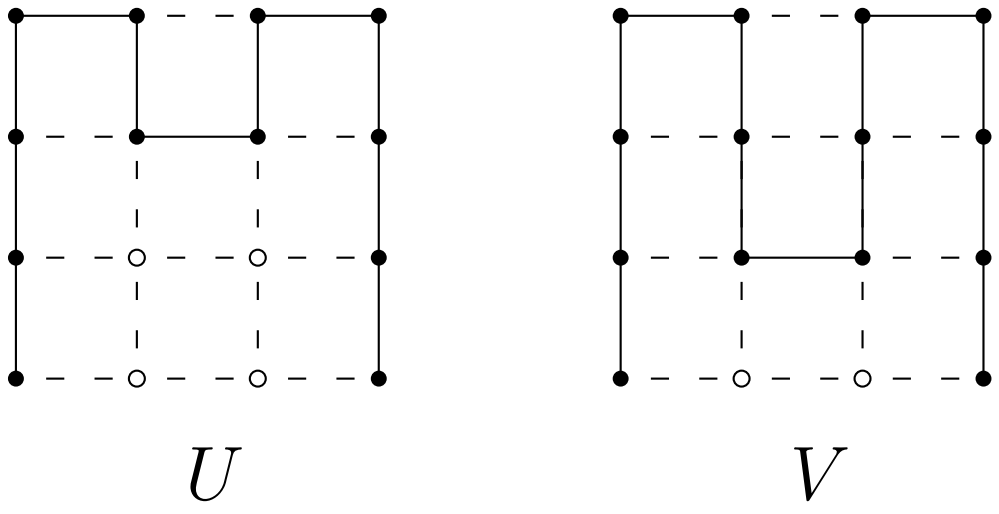
\begin{figure}[h]
\begin{center}
\begin{picture}(80,43)
\put(0,10){
\begin{picture}(30,33)
\put(0,0){\line(0,1){30}}
\put(30,0){\line(0,1){30}}
\put(0,30){\line(1,0){10}}
\put(10,20){\line(1,0){10}}
\put(10,20){\line(0,1){10}}
\put(20,20){\line(0,1){10}}
\put(20,30){\line(1,0){10}}
\multiput(0,0)(30,0){2}{\circle*{1.2}}
\multiput(0,10)(30,0){2}{\circle*{1.2}}
\multiput(0,20)(10,0){4}{\circle*{1.2}}
\multiput(0,30)(10,0){4}{\circle*{1.2}}
\multiput(10,0)(10,0){2}{\circle{1.5}}
\multiput(10,10)(10,0){2}{\circle{1.5}}
\multiput(12.5,30)(4,0){2}{\line(1,0){1.5}}
\multiput(2.5,20)(4,0){2}{\line(1,0){1.5}}
\multiput(22.5,20)(4,0){2}{\line(1,0){1.5}}
\multiput(2.5,10)(4,0){2}{\line(1,0){1.5}}
\multiput(12.5,10)(4,0){2}{\line(1,0){1.5}}
\multiput(22.5,10)(4,0){2}{\line(1,0){1.5}}
\multiput(2.5,0)(4,0){2}{\line(1,0){1.5}}
\multiput(12.5,0)(4,0){2}{\line(1,0){1.5}}
\multiput(22.5,0)(4,0){2}{\line(1,0){1.5}}
\multiput(10,2.5)(0,4){2}{\line(0,1){1.5}}
\multiput(20,2.5)(0,4){2}{\line(0,1){1.5}}
\multiput(10,12.5)(0,4){2}{\line(0,1){1.5}}
\multiput(20,12.5)(0,4){2}{\line(0,1){1.5}}
\put(14,-10){\Large $U$}
\end{picture}
}
\put(50,10){
\begin{picture}(30,33)
\put(0,0){\line(0,1){30}}
\put(30,0){\line(0,1){30}}
\put(0,30){\line(1,0){10}}
\put(10,10){\line(1,0){10}}
\put(10,10){\line(0,1){20}}
\put(20,10){\line(0,1){20}}
\put(20,30){\line(1,0){10}}
\multiput(0,0)(30,0){2}{\circle*{1.2}}
\multiput(0,10)(10,0){4}{\circle*{1.2}}
\multiput(0,20)(10,0){4}{\circle*{1.2}}
\multiput(0,30)(10,0){4}{\circle*{1.2}}
\multiput(10,0)(10,0){2}{\circle{1.5}}
%
\multiput(12.5,30)(4,0){2}{\line(1,0){1.5}}
\multiput(2.5,20)(4,0){2}{\line(1,0){1.5}}
\multiput(22.5,20)(4,0){2}{\line(1,0){1.5}}
\multiput(2.5,10)(4,0){2}{\line(1,0){1.5}}
\multiput(12.5,20)(4,0){2}{\line(1,0){1.5}}
\multiput(22.5,10)(4,0){2}{\line(1,0){1.5}}
\multiput(2.5,0)(4,0){2}{\line(1,0){1.5}}
\multiput(12.5,0)(4,0){2}{\line(1,0){1.5}}
\multiput(22.5,0)(4,0){2}{\line(1,0){1.5}}
\multiput(10,2.5)(0,4){2}{\line(0,1){1.5}}
\multiput(20,2.5)(0,4){2}{\line(0,1){1.5}}
\multiput(10,12.5)(0,4){2}{\line(0,1){1.5}}
\multiput(20,12.5)(0,4){2}{\line(0,1){1.5}}
\put(14,-10){\Large $V$}
\end{picture}
}

\end{picture}
\end{center}
\caption{\label{fig-patternUVsaw} 
An example  of patterns $U$ and $V$  satisfying (CA5$'$) for self-avoiding walks in Hyp$_d$, drawn using the conventions of Figure \ref{fig-patternex1}.  Since $V$ has two more vertices than $U$, we need $C_N$ to be the set of SAWs of length $2N+X$, where $X$ is either 0 or 1.}
\end{figure}






To describe the Ratio Limit Theorem, we introduce two more properties.  We label the first one
as an axiom, (CA6), since it plays that role in \cite{Ma99}.  
The second property, (RLP), is the conclusion of the Ratio Limit Theorem.

\begin{verse}
 (CA6): There is a constant $\Upsilon>0$ so that $\mathcal{G}_{N+1}\geq\Upsilon\mathcal{G}_N$ for all sufficiently large $N$.
\end{verse}
\[
 \hbox{(RLP) [Ratio Limit Property]:}\hspace{12mm}
 \displaystyle\lim_{N\to\infty}\frac{\mathcal{G}_{N+1}}{\mathcal{G}_N}=\lambda.
 \hspace{18mm}
\]
The following result is Theorem 2.2 of \cite{Ma99}\footnote{The journal version of~\cite{Ma99} has a typesetting error. The symbol `$\Upsilon$' was omitted in the statement of Theorem~2.2 and throughout that paper. Our use of $\Upsilon$ is consistent with the preprint available at~https://arxiv.org/pdf/math/9902161.}.
\begin{theorem}[Ratio Limit Theorem of \cite{Ma99}]
    \label{thm-rlt}
If (CA1\,$'$), (CA3), (CA5\,$'$), and (CA6) all 
hold, then (RLP) also holds.  
\end{theorem}
In particular, (CA6) and hence (RLP) are known to hold for those families of
clusters listed in parts (a) and (b) of Theorem \ref{thm-patt1} \cite{Ma99,K63}, and part (c) is similar to (b); see beginning of Section \ref{sec:applic}. 
(In parts (b) and (c), we need to define $C_N$ as in Remark~\ref{rem-Cndef} and in Figure~\ref{fig-patternUVsaw}).

\medskip

A new contribution of the present paper is Theorem \ref{thm-strong_RLT} below, which says that  we do not need to include (CA6) as a separate 
assumption in Theorem~\ref{thm-rlt}, as it follows from the other assumptions.  This is stated and proved in Lemma~\ref{lem-trick}.

\section{The $\Upsilon$-Trick}\label{sec:trick}
The main result of this section is Lemma~\ref{lem-trick}, which allows us to restate the Ratio Limit Theorem with fewer hypotheses.  

\begin{theorem}[Strengthened Ratio Limit Theorem]\label{thm-strong_RLT}
    If Axioms (CA1\,$'$), (CA3), and (CA5\,$'$) hold, then
    \[  \displaystyle\lim_{N\to\infty}\frac{\mathcal{G}_{N+1}}{\mathcal{G}_N}=\lambda.
    \]
\end{theorem}

\begin{lemma}\label{lem-trick}
    If (CA1\,$'$) and (CA5\,$'$) hold, then so does (CA6). 
\end{lemma}

\noindent
\textbf{Proof:}  Let~$U$ and~$V$ be a pair of proper patterns satisfying~(CA5$'$) along with the constant~$\theta$. 
    For this pair, we define $\mathcal{G}_N(\geq i,\geq j)$ to be the weighted sum of 
    clusters $G$ in $C^*_N$ with $|\tau_U(G)|\geq i$ and $|\tau_V(G)|\geq j$. 
    Since~$U$ and~$V$ are common, we may choose an~$\varepsilon>0$ so that $\mathcal{G}_N(\geq\varepsilon N, \geq \varepsilon N)\ge\frac{1}{2}\mathcal{G}_N$ for all sufficiently large $N$. 
    
    We say that $U$-patterns occur before $V$-patterns (respectively, $V$-patterns before $U$-patterns) in a cluster $G$ if the lexicographically smallest member of $\tau_U(G)\cup\tau_V(G)$, which we denote $\vec{u}_G$, is in $\tau_U(G)$ (respectively, in $\tau_V(G))$. 
    Let~$A$ be the set of clusters of size $N$ in which~$U$ and~$V$ both occur at least $\varepsilon N$ times and in which~$U$-patterns occur before~$V$-patterns. Let~$B$ be the set defined the same way
    except that $V$-patterns need to occur before $U$-patterns. Also, we'll use shorthand for the weighted sums $\hat{\mathcal{A}}=\sum_{G\in A}wt(G)$, and $\hat{\mathcal{B}}=\sum_{G\in B}wt(G)$. 
    
    Consider all pairs $(G, \vec{x})$ with $G\in B$ and $\vec{x}\in\tau_U(G)$ along with the map $\varphi$ that takes any such pair to $G[U+\vec{x}\mapsto V+\vec{x}][V+\vec{u}_G\mapsto U+\vec{u}_G]$. 
    All images $\varphi(G,\vec{x})$ are elements of $A$ for any pair by (CA5$'$). The function $\varphi$ isn't injective, but we can bound its non-injectivity. 
    We can reconstruct the indeterminate cluster $G$ from its image $\varphi(G,\vec{x})$ if the vector $\vec{x}$ is known. 
    By (CA1$'$), there exists a positive constant $\Delta_2$ so that no cluster in $C_N$ contains more than $\Delta_2N$ translates of~$U$, so there are at most $\Delta_2N$ choices for $\vec{x}$. Combining everything we've learned, 
    \begin{align*}
        \Delta_2N\sum_{G\in A}wt(G) \; &\geq \sum_{\substack{G\in B\\ \vec{x}\in\tau_U(G)}}wt(\varphi(G,\vec{x}))&\\
        &=\sum_{\substack{G\in B\\  \vec{x}\in\tau_U(G)}}   \theta^{-1}\theta\, wt(G)& \text{(CA5$'$)(iv)}\\
        &\geq\; \varepsilon N\sum_{G\in B} wt(G). 
    \end{align*}
    Therefore, $\hat{\mathcal{A}}\geq\frac{\varepsilon}{\Delta_2}\hat{\mathcal{B}}$. Since $\hat{\mathcal{A}}+\hat{\mathcal{B}}\geq\frac12\mathcal{G}_N$, it follows that $\hat{\mathcal{A}}\geq\frac12(1+\frac{\Delta_2}{\varepsilon})^{-1}\mathcal{G}_N$. Notice that the map $A\mapsto C_{N+1}^*:G\mapsto G[U+\vec{u}_G\mapsto V+\vec{u}_G]$ is an injection because $\vec{u}_G$ is the same for $G$ as for its image. 
    Therefore, 
    \begin{align*}
        \sum_{G\in C_{N+1}^*} wt(G) &\ge\sum_{G\in A}wt(G[U+\vec{u}_G\mapsto V+\vec{u}_G])&\\
        &=\theta\sum_{G\in A}wt(G). &\text{(CA5$'$)(iv)}
    \end{align*}
    The result follows if $\Upsilon=\frac\theta2(1+\frac{\Delta_2}{\varepsilon})^{-1}$. 
\hfill  $\Box$

\subsection{Some Immediate Applications}
   \label{sec:applic}
In many examples, it is routine to prove the inequality (CA6) by adding one or two bonds to 
the lexicographically largest part of a cluster, as in our proof of Lemma \ref{lem.NvsN+2}, or Proposition 3.5
of \cite{Ma99} or page 230 of \cite{MS}. The Ratio Limit Property thus follows for each kind of cluster mentioned
in Theorem \ref{thm-patt1}.   Additional examples
for which this is the case, and for which (RLP) follows readily, 
include the following.

\smallskip
\noindent
\underline {(a) Irreducible bridges}. 
Recall the definition of bridge from Section \ref{sec:defs}.
We also introduce the following definition.
Given two SAWs $\omega=(\omega(0),\ldots,\omega(N))$ and $\psi=(\psi(0),\ldots,\psi(M))$, the concatenation $\omega\circ\psi$ is the $(N+M)$-step walk 
(not necessarily self-avoiding) 
\[  (\omega\circ\psi)(i) \;=\;  \begin{cases}
     \omega(i) & \hbox{if $0\leq i\leq N$} \\
     \omega(N)+\psi(i-N)-\psi(0)  & \hbox{if $N<i\leq N+M$}.
  \end{cases}
\]
The concatenation of two bridge is always another bridge.  We say that a bridge is irreducible if it cannot be expressed as the concatenation of two bridges. 
Thus every bridge has a unique representation as the concatenation of one or more irreducible bridges.
Let $I_N$ be the number of $N$-step irreducible bridges starting at the origin.  
It is known that the growth constant for $\{I_N\}$ equals $\mu$, the growth constant for 
SAWs (\cite{MS}, Corollary 4.4.3), and hence any pattern that is common for SAWs is common
for irreducible bridges.  
As in the paragraph following (CA5$'$), we let $C_N$ be the set of $(2N+X)$-step irreducible bridges,
where $X$ is fixed to be either 0 or 1.  Then axiom (CA5$'$) holds with the patterns of Figure \ref{fig-patternUVsaw},  and it then follows from 
Theorem \ref{thm-strong_RLT} 
that $\lim_{N\rightarrow\infty}I_{N+2}/I_N\,=\,\mu^2$.
We remark that Lemma \ref{lem-trick} is not essential in this example, as it is 
straightforward to prove $I_{N+2}\geq I_N$ by modifying a given irreducible bridge 
near a site of largest (or smallest) $x_2$ coordinate,  as in the proof of Lemma \ref{lem.NvsN+2}.

\smallskip
\noindent
\underline {(b) Entangled clusters}.  To study knotting and linking in three dimensions, one could consider unions of lattice animals that are topologically linked but not necessarily connected.
An entangled cluster \cite{GrHo} is a finite subgraph of a three-dimensional lattice whose components
cannot be separated from one another by a surface homeomorphic to the surface of a ball.
Let $C_N$ be the set of entangled clusters in Hyp$_3$ with $N$ sites.
Axiom (CA3) holds because entangled clusters have a finite growth constant \cite{AtMa}, and (CA5$'$)
holds with the patterns of Figure~\ref{fig-patternUVtree} (the proof that they are common is 
exactly the same as the proof in~\cite{Ma99} that they are common for lattice animals, using Axiom (CA4) in that paper).  Thus Theorem \ref{thm-strong_RLT} implies
that $|C^*_{N+1}|/|C^*_N|$ converges to the growth constant.  As in~(a), we remark that it 
is straightforward to prove (CA6) directly.

\smallskip

In  notable contrast to (a) and (b) are the following examples of clusters where a proof of (CA6) is not readily apparent.
In each of these examples, the new clusters are a subset of one of the standard sets of clusters,
and it turns out that they have the same growth constant, which immediately implies that 
any common pattern for the larger set of clusters must also be common for the subset.

\smallskip
\noindent
\underline{(c) SAWs in wedges}.
A wedge is a region of the form
$\angle\,=\{\vec{x}\in \mathbb{Z}^d:  x_1\geq 0, 0\leq x_i\leq f_i(x_1), i=2,\ldots,d\}$ for given
functions $f_i$ from $\mathbb{N}_0$ to $\mathbb{N}_0$.  Let $w^{\angle}_N$ be the 
number of $N$-step SAWs contained in $\angle$ that start at the origin.  Assume that 
$\lim_{x\rightarrow\infty}f_i(x)=\infty$ for every $i$.  Then $\lim_{N\rightarrow\infty}\left(w^{\angle}_N\right)^{1/N}=\mu$  \cite{HW}.
One can try to show that $w_N^{\angle}\leq w^{\angle}_{N+2}$
by modifying a SAW in $\angle$ near a site $\vec{x}$ of the SAW in $\angle$ with maximal $x_1$ coordinate,
but the freedom to do so may be limited since the functions $f_i$ are not necessarily monotone.  However, Theorem \ref{thm-strong_RLT} is applicable because (CA5') holds with the patterns of
Figure \ref{fig-patternUVsaw} (using Theorem \ref{thm-patt1} to prove that they are common).
It follows that $w_{N+2}^{\angle}/w^{\angle}_N$ converges to $\mu^2$ under the assumed conditions
on the $f_i$'s.

\smallskip
\noindent
\underline{(d) Totally concave polyominoes (TCPs)}. 
These can be viewed as site animals $G$ in the square 
lattice with the property that for every integer $k$, the sites and bonds of $G$ in the line $x=k$ 
do not form 
a connected subgraph (and similarly for the line $y=k$).
That is, $\{j\in \mathbb{Z}: (k,j)\in S(G)\}$ is not a nonempty set of consecutive integers
(and neither is $\{i\in \mathbb{Z}: (i,k)\in S(G)\}$). TCPs were recently shown to have the same growth constant as regular polyominoes (i.e.\ site animals in the square lattice) in a project by the authors and others~\cite{Ba25}. To the best of our knowledge, however, no proof of (CA6) for TCPs exists that is not essentially our Lemma~\ref{lem-trick}. In fact, a (much less general) version of Lemma~\ref{lem-trick} first appeared in~\cite{Ba25} to prove the ratio limit property for TCPs using a specified pair of patterns $U$ and $V$.

\smallskip
\noindent
\underline{(e) Endless SAWs \cite{Clis}}.  
A SAW $\omega$ is endless if the concatenation 
$\omega\circ\omega\circ \cdots \circ \omega$
of $k$ copies of $\omega$ is self-avoiding for every $k\geq 1$ (recall the definition of
concatenation from item (a) above). 
See Figure \ref{fig-exendless} for an example.
\setlength{\unitlength}{0.7mm}
\begin{figure}[h]
\begin{center}
\begin{picture}(60,42)
\put(0,10){\line(0,1){30}}
\put(0,40){\line(1,0){10}}
\put(10,30){\line(1,0){10}}
\put(10,30){\line(0,1){10}}
\put(20,30){\line(0,1){10}}
\put(20,40){\line(1,0){10}}
\put(30,0){\line(0,1){40}}
\put(30,0){\line(1,0){30}}
\put(60,0){\line(0,1){20}}
\put(50,20){\line(1,0){10}}
\put(40,10){\line(1,0){10}}
\put(50,10){\line(0,1){10}}
\multiput(0,10)(0,10){4}{\circle*{1.2}}
\multiput(10,40)(10,0){2}{\circle*{1.2}}
\multiput(10,30)(10,0){2}{\circle*{1.2}}
\multiput(30,0)(0,10){5}{\circle*{1.2}}
\multiput(40,0)(10,0){3}{\circle*{1.2}}
\multiput(40,10)(10,0){3}{\circle*{1.2}}
\multiput(50,20)(10,0){2}{\circle*{1.2}}
\put(3,8){$\vec{0}$}
\end{picture}
\end{center}
\caption{\label{fig-exendless} 
A 20-step endless self-avoiding walk in Hyp$_2$.}
\end{figure}
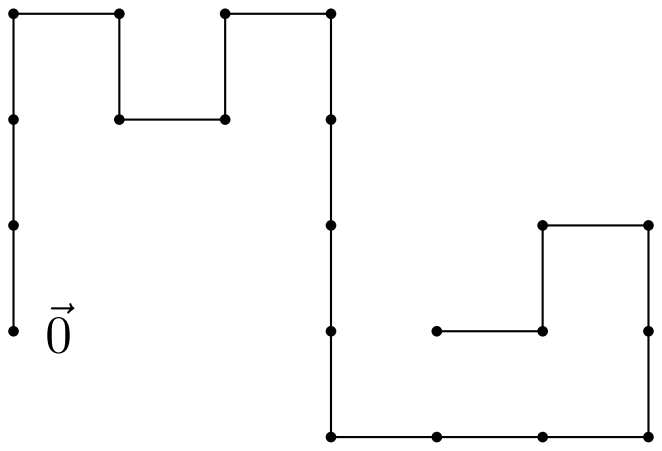
Let $e_N$ be the number of endless $N$-step SAWs starting at the origin. 
In particular, every bridge is endless, and it follows that the growth constant of endless SAWS is $\mu$ \cite{Clis}.   
As in (c) above, we can use Theorem \ref{thm-strong_RLT} with the patterns of 
Figure \ref{fig-patternUVendless} to prove that $e_{N+2}/e_N$ converges to $\mu^2$ in the square lattice Hyp$_2$.  
Notice that we cannot use the patterns of Figure \ref{fig-patternUVsaw} because of counterexamples such 
as Figure \ref{fig-exendless}, which shows an endless SAW that does not remain endless if we replace the 
occurrence of $U$ by an occurrence of $V$ (both from Figure \ref{fig-patternUVsaw}).
To prove the Ratio Limit Property above two dimensions, one can add edges to the 
patterns in Figure \ref{fig-patternUVsaw} that prevent any other part of the SAW from occupying 
the two sites in $S(V)\setminus S(U)$, as Figure \ref{fig-patternUVendless} does in two dimensions.
We also observe that it is not immediately obvious how to  prove 
that $e_{N+2}\geq e_N$, since an attempt to add bonds to $\omega$ could produce an intersection 
in $\omega\circ\omega$, for example.

\setlength{\unitlength}{0.8mm}
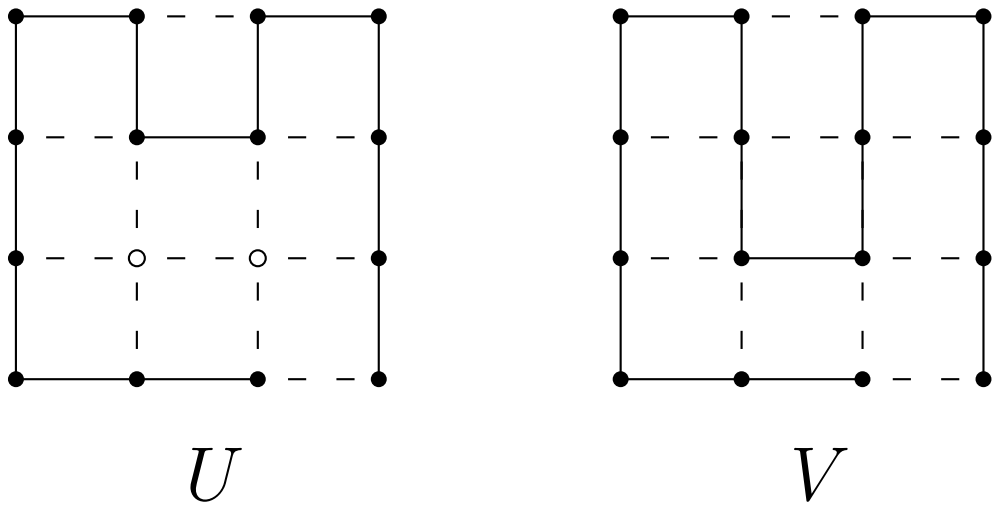
\begin{figure}[h]
\begin{center}
\begin{picture}(80,43)
\put(0,10){
\begin{picture}(30,33)
\put(0,0){\line(0,1){30}}
\put(30,0){\line(0,1){30}}
\put(0,30){\line(1,0){10}}
\put(10,20){\line(1,0){10}}
\put(10,20){\line(0,1){10}}
\put(20,20){\line(0,1){10}}
\put(20,30){\line(1,0){10}}
\put(0,0){\line(1,0){20}}
\multiput(0,0)(30,0){2}{\circle*{1.2}}
\multiput(0,10)(30,0){2}{\circle*{1.2}}
\multiput(0,20)(10,0){4}{\circle*{1.2}}
\multiput(0,30)(10,0){4}{\circle*{1.2}}
\multiput(10,0)(10,0){2}{\circle*{1.2}}
\multiput(10,10)(10,0){2}{\circle{1.5}}
\multiput(12.5,30)(4,0){2}{\line(1,0){1.5}}
\multiput(2.5,20)(4,0){2}{\line(1,0){1.5}}
\multiput(22.5,20)(4,0){2}{\line(1,0){1.5}}
\multiput(2.5,10)(4,0){2}{\line(1,0){1.5}}
\multiput(12.5,10)(4,0){2}{\line(1,0){1.5}}
\multiput(22.5,10)(4,0){2}{\line(1,0){1.5}}
\multiput(22.5,0)(4,0){2}{\line(1,0){1.5}}
\multiput(10,2.5)(0,4){2}{\line(0,1){1.5}}
\multiput(20,2.5)(0,4){2}{\line(0,1){1.5}}
\multiput(10,12.5)(0,4){2}{\line(0,1){1.5}}
\multiput(20,12.5)(0,4){2}{\line(0,1){1.5}}
\put(14,-10){\Large $U$}
\end{picture}
}
\put(50,10){
\begin{picture}(30,33)
\put(0,0){\line(0,1){30}}
\put(30,0){\line(0,1){30}}
\put(0,30){\line(1,0){10}}
\put(10,10){\line(1,0){10}}
\put(10,10){\line(0,1){20}}
\put(20,10){\line(0,1){20}}
\put(20,30){\line(1,0){10}}
\put(0,0){\line(1,0){20}}
\multiput(0,0)(30,0){2}{\circle*{1.2}}
\multiput(0,10)(10,0){4}{\circle*{1.2}}
\multiput(0,20)(10,0){4}{\circle*{1.2}}
\multiput(0,30)(10,0){4}{\circle*{1.2}}
\multiput(10,0)(10,0){2}{\circle*{1.2}}
%
\multiput(12.5,30)(4,0){2}{\line(1,0){1.5}}
\multiput(2.5,20)(4,0){2}{\line(1,0){1.5}}
\multiput(22.5,20)(4,0){2}{\line(1,0){1.5}}
\multiput(2.5,10)(4,0){2}{\line(1,0){1.5}}
\multiput(12.5,20)(4,0){2}{\line(1,0){1.5}}
\multiput(22.5,10)(4,0){2}{\line(1,0){1.5}}
\multiput(22.5,0)(4,0){2}{\line(1,0){1.5}}
\multiput(10,2.5)(0,4){2}{\line(0,1){1.5}}
\multiput(20,2.5)(0,4){2}{\line(0,1){1.5}}
\multiput(10,12.5)(0,4){2}{\line(0,1){1.5}}
\multiput(20,12.5)(0,4){2}{\line(0,1){1.5}}
\put(14,-10){\Large $V$}
\end{picture}
}

\end{picture}
\end{center}
\caption{\label{fig-patternUVendless} 
An example  of patterns $U$ and $V$  satisfying (CA5$'$) for endless self-avoiding walks in Hyp$_2$, drawn using the conventions of Figure \ref{fig-patternex1}. 
}
\end{figure}

\section{Common patterns}
    \label{sec:common}
The lemma of this section is motivated by classes of clusters that 
are proper sub-classes of clusters for which we know that the Pattern Theorem holds. (Recall the discussion following Theorem \ref{thm-patt1}).  
Practically, the lemma should be understood as a device to transfer the commonness of patterns with small forbidden regions to ones with larger forbidden regions in the case that it is easier to prove commonness for the patterns with small forbidden regions. 
It will be needed in Section~\ref{sec:fixedhomeo}, where it is easier to to prove commonness for $V$ than it is for $U$. 

Lemma \ref{lem-VcommonU} is essentially a part of the argument in \cite{K63} (also described in the proof of 
Theorem 7.2.3 of \cite{MS}).

\begin{lemma}
  \label{lem-VcommonU}
For a given class of clusters, assume that Cluster Axioms
(CA1\,$'$) and (CA3) hold.   
Let $U$ and $V$ be patterns satisfying  (CA5\,$'$) except that they are not assumed to be common.  If $V$ is common, then $U$ is also common.
\end{lemma}

\noindent
\textbf{Proof:}
Assume that $V$ is common but $U$ is not, and we shall 
derive a contradiction.
Choose $\epsilon>0$ such that 
$\limsup_{N\rightarrow\infty}\left(\mathcal{G}_N[\leq 
\epsilon N,V]\right)^{1/N}  \;< \;  \lambda$. 
Let $\delta$ be such that $0<\delta<\epsilon/2$,
whose exact value will be unspecified until the end of the proof.  Define the subset of clusters 
\[   \tilde{C}_N \;=\;  \{G\in C_N^*:  \left|\tau_V(G)\right| \geq \epsilon N, \,|\tau_U(G)|\leq \delta N\}.
\]

By the choice of $\epsilon$ and the assumption that $U$ is not common, it follows that 
\begin{equation}
   \label{eq.limtildeC}
   \limsup_{N\rightarrow\infty}\left(\sum_{G\in \tilde{C}_N}
   wt(G)\right)^{1/N} \;=\; \lambda\,.
\end{equation}
Let $s=\lfloor \delta N\rfloor$.  
Let $\textit{TRIPLE}_N$ be the set of all triples $(G,F,J)$ such 
that $G\in \tilde{C}_N$, $J\subset \tau_V(G)$, $|J|=s$, 
and $F$ is the cluster obtained from $G$ by changing 
$V+\vec{x}$ to $U+\vec{x}$ for every $\vec{x}\in J$.  (That is, if
$J=\{\vec{x}_1,\ldots,\vec{x}_s\}$ and $G_{i}=G_{i-1}[V+\vec{x}_i\mapsto U+\vec{x}_i]$ for $i=1,\ldots,s$ with $G_0=G$, then $F=G_{s}$.
Note that in this situation, (CA5$'$) implies that 
$G_i\in C_{N-i}$ and $wt(G_i)=\theta^{-i}\,wt(G)$
for each $i$.)

Next, let 
\[  T_N  \;=\; \sum_{(G,F,J)\,\in \,\textit{TRIPLE}_N}wt(G) \,.
\]

On the one hand, 
since each $G$ in $\tilde{C}_N$ has at least 
$\binom{\lfloor \epsilon N\rfloor}{s}$ possibilities for
the set $J$, we see that
\begin{equation}
   \label{eq.Tlower}
   T_N   \;\geq \;  \sum_{G\in \tilde{C}_N} wt(G) \,
   \binom{\lfloor \epsilon N\rfloor}{s} \,.
\end{equation}
On the other hand, each $F$ in $C_{N-s}$ that 
belongs to some triple in $\textit{TRIPLE}_N$
has at most $2s$ occurrences of $U$. Therefore
such an $F$ has
at most $2^{2s}$ triples $(G,F,J)$ in $\textit{TRIPLE}_N$ to which it could belong, with each such $G$ having $wt(G)\,=\,\theta^{s}\,wt(F)$.  Thus we have
\begin{equation}
  \label{eq.Tupper}
  T_N \;\; \leq \;\; \sum_{F\in C^{*}_{N-s}}\theta^{s}
    \,wt(F)  \, 2^{2s}
    \;\;= \;\;   (4\theta)^s \,\mathcal{G}_{N-s}\,.
\end{equation}
Now combine the inequalities in Equations (\ref{eq.Tlower}) and (\ref{eq.Tupper}), take $N^{th}$
roots, and use Equation (\ref{eq.limtildeC}) to obtain
\begin{equation}
  \label{eq.4thetalambda}
  (4\theta)^{\delta} \, \lambda^{1-\delta}   
 \; \geq \;  \lambda \, \lim_{N\rightarrow\infty} \binom{\lfloor \epsilon N\rfloor}{\lfloor \delta N\rfloor}^{1/N}
\;=\;  \lambda  \,\frac{\epsilon^{\epsilon}}{\delta^{\delta}\,(\epsilon-\delta)^{\epsilon-\delta}},
\end{equation}
where the equality follows from Stirling's formula.
Writing $t=\delta/\epsilon \in (0,1/2)$, we deduce from
Equation (\ref{eq.4thetalambda}) that
\begin{equation}
   \label{eq.4thetalambda2}
   1 \;\;\leq \;\;   (4\theta/\lambda)^{\delta}\,t^{\delta} \, 
   (1-t)^{\epsilon-\delta}   \;\;=\;\;    \rho(t)^{\epsilon}
\end{equation}
where $\rho(t) \,=\, (4\theta/\lambda)^t \,t^t \, (1-t)^{1-t}$.  Using basic calculus, we find that 
$\lim_{t\rightarrow 0+}\rho(t)=1$ and 
$\lim_{t\rightarrow 0+}\rho'(t)=-\infty$.
Therefore Equation (\ref{eq.4thetalambda2}) cannot hold
for all $t$ in $(0,1/2)$.  This contradiction completes the proof.
\hfill  $\Box$

\section{Fixed Homeomorphism Types}
   \label{sec:fixedhomeo}

\subsection{Graph-Theoretical Definitions}  
  \label{subsec-graphdefs}

We begin with some definitions from basic graph theory that are needed in Sections \ref{sec:fixedhomeo} and \ref{sec-oNbranches}. 
\begin{definition}
    A cycle in a multigraph~$H$ is a sequence of edges and vertices $v_0,e_1,v_1,e_2,....,e_m,v_m$ such that $e_i=\{v_{i-1},v_i\}$ for each $i=1,\cdots,m$ and $v_0=v_m$. An Eulerian cycle is a cycle that contains every edge of~$H$ exactly once. 
    
    
    A subdivision of a graph $G$ is obtained by inserting new vertices into some or all of its edges, thereby replacing edges with paths. 
    
    Two multigraphs $G$ and $H$ are called homeomorphic when there exist subdivisions $G'$ and $H'$ of $G$ and $H$ respectively that are isomorphic. 
\end{definition}

\setlength{\unitlength}{0.7mm} 
It is well known that a connected multigraph has an Eulerian cycle if and only if it contains no vertices of odd degree (see for instance Theorem~A12 of~\cite{GW77}). Let $\mathcal{H}_d$ be the set containing the connected multigraphs which have no vertices of degree two or greater than~$2d$, as well as the multigraph with one vertex and one edge (i.e., a single loop). We call an element~$H\in\mathcal{H}_d$ a homeomorphism type, and say a bond animal $G$ has the homeomorphism type $H$ if $G$ and $H$ are homeomorphic graphs. 
For example, the two animals of solid lines and dots in Figure \ref{fig-patternUVtree} are homeomorphic, and each has the homeomorphism type \;

\begin{picture}(10,6)
\put(0,0){\line(1,0){10}}
\put(4.9,0){\line(0,1){5}}
\put(0,0){\circle*{1}}
\put(5,0){\circle*{1}}
\put(10,0){\circle*{1}}
\put(5,5){\circle*{1}}
\end{picture}\,. 
The three animals in Figure~\ref{fig-construction_for_odd} below are also homeomorphic, and they are of the homeomorphism type \;

\begin{picture}(10,6)
\put(0,2){\line(1,0){5}}
\put(0,2){\circle*{1}}
\put(5,2){\circle*{1}}
\put(7.5,2){\circle{5}}
\end{picture}\,. 
We may also call such~$G$ an embedding of~$H$. 
In that case there is a natural bijection that takes edges of $H$ to branches of $G$ and vertices of $H$ to sites of the same degree in such a way that all incidences are preserved. We shall call such a map a homeomorphism. The notation 
$A_N[H]$ denotes the set of all bond animals in the $d$-dimensional hypercubic lattice with~$N$ bonds that are homeomorphic to~$H$. 
The choice to count by bonds instead of sites is 
insignificant but convenient in this section. If instead $B_N[H]$ is the set of bond animals with~$N$ sites, then $B_N[H]=A_{N-r}[H]$ where $r=|E(H)|-|V(H)|$. Thus all of this section's results have obvious analogues when counting by sites. 

\begin{definition}
   \label{def-branch}
(a)  An internally self-avoiding walk (IntSAW) is a walk that is self-avoiding except perhaps at its endpoints.  More precisely, an $N$-step IntSAW in the lattice $L$ consists of sites  $\sigma(0),\sigma(1),\ldots,\sigma(N)\in S(L)$ and bonds $\{\sigma(i-1),\sigma(i)\}\in B(L)$ ($i=1,\ldots,N)$ such that $\sigma(0),\sigma(1),\ldots,\sigma(N-1)$ are distinct.
If $\sigma(0)=\sigma(N)$, then we also require that $N>2$. 
\\
(b)  Let $G$ be a lattice animal.  A branch of $G$ of length $N$ is an internally self-avoiding walk 
$\sigma=(\sigma(0),\ldots,\sigma(N))$ that is contained in $G$ with the property that 
the degrees of $\sigma(0)$ and $\sigma(N)$ in $G$ are not equal to 2, and that every other 
$\sigma(i)$ has degree 2 in $G$.
\end{definition}
Observe that in (b), the set of branches partitions the set of edges of $G$ (except in the special case that $G$ is a self-avoiding polygon, which has no branches). 

We write $\overline{w}_{\ell}$ for the number of $\ell$-step internally self-avoiding walks that start at the origin. 
Since $w_{\ell} \,\leq \,\overline{w}_{\ell}\,\leq\, 2d\,w_{\ell-1}$, it is clear that
\begin{equation}
     \label{eq.wbar}  \lim_{\ell\rightarrow\infty}\overline{w}_{\ell}^{1/\ell}  \;=\; \mu.
\end{equation}

\subsection{Embeddings and the Ratio Limit Property}
   \label{sec-embedRLP}

In this section, $C_N$ denotes 
$A_{2N+X}[H]$, where $H\in\mathcal{H}_d$ and $X$ is fixed to be either 0 or 1, and we'll use $A_{2N+X}^*[H]$ to denote the elements of $A_{2N+X}[H]$ for which the origin is the lexicographically least site. That is, $A_{2N+X}^*[H]=C_N^*$. 
The purpose of this section is to prove Theorem~\ref{thm-homeo_RLT}, the ratio limit theorem for the families~$C_N$. We will need to verify (CA1$'$), (CA3), and (CA5$'$). 
Though Section~\ref{sec:trick} offers an alternative, we also provide Lemma~\ref{lem.NvsN+2}, which verifies (CA6) by construction. 
\begin{theorem}
\label{thm-homeo_RLT}
    If~$H$ has no Eulerian cycle, then 
    \[
    \lim_{N\to\infty}\frac{|A^*_{2N+2}[H]|}{|A^*_{2N}[H]|} \;=\; \mu^2 \;=\;\lim_{N\to\infty}\frac{|A^*_{2N+3}[H]|}{|A^*_{2N+1}[H]|}. 
    \]
    Otherwise, the first equality holds and~$A^*_{k}[H]=\emptyset$ for odd~$k$. 
\end{theorem}

Property (CA3) is proved in Proposition \ref{prop-homeo_gc}, which in turn requires
Lemmas~\ref{lem-all_homeotopies_are_embeddable} and~\ref{lem-even_odd}. 
Lemma~\ref{lem-all_homeotopies_are_embeddable} is in a sense a more general version of Lemma~4.1(A) of~\cite{SSW92}. There, only the three-dimensional case is proved. In both lemmas we will consider the \textit{doubling} of an animal $G\subset\text{Hyp}_d$, denoted by $\texttt{Db}(G)$, which is the animal induced by the sites $S(\texttt{Db}(G))=\{2\vec{s}_1, 2\vec{s}_2, \vec{s}_1+\vec{s}_2:\{ \vec{s}_1,\vec{s}_2\}\in B(G)\}$. The effect of doubling an animal is to subdivide every edge once. Notice that every site $\vec{s}\in S(\texttt{Db}(G))$ has at most one odd coordinate. 

\begin{lemma}\label{lem-all_homeotopies_are_embeddable}
    For $d>2$ and a connected multigraph $H$, there is a subgraph of the $d$-dimensional hypercubic lattice that is homeomorphic to $H$ if and only if $H$ has maximum degree at most $2d$. 
\end{lemma}

\noindent
\textbf{Proof:}
    The contrapositive of the forward direction is immediate. If $H$ has a vertex of degree more than $2d$, then no subdivision of $H$ is isomorphic to a subgraph of $\text{Hyp}_d$. 
    
    To prove the converse, we proceed by induction on~$m=|E(H)|$. If~$m=1$, then~$H$ is either the unique multigraph with one edge and one vertex or the unique graph with one edge. In the former case, any SAP shows that the result holds, and in the latter case any SAW does. Therefore the result holds when~$m=1$. 
    
    Now suppose $m>1$ and that the result holds for the case $m-1$. We have two cases. Either $H$ has a vertex of degree one or not. In the first case, let $u$ be a vertex of degree one and let $\{u,v\}\in E(H)$ be the edge incident to $u$. Deleting $\{u,v\}$ from $H$ leaves the isolated vertex $u$ and a connected graph $H'\in\mathcal{H}_d$ with $m-1$ edges. By the inductive hypothesis, there exists an animal $G\subset\text{Hyp}_d$ that is homeomorphic to $H'$. Moreover, $H'$ is homeomorphic to $\texttt{Db}(G)$. 
    Consider a homeomorphism $h:H'\mapsto G$.
    Then $\deg v<2d$ in $H'$, so there is a bond of Hyp$_d$ $\{ h(v),\vec{s}\}\notin B(G)$. Because of that exclusion, neither the site $h(v)+\vec{s}$ nor the bond $\{2h(v),h(v)+\vec{s}\}$ are contained in $\texttt{Db}(G)$. Therefore, if $G'\subset\text{Hyp}_d$ has the sites~$S(\texttt{Db}(G))\cup\{\vec{s}+h(v)\}$ and the bonds~$B(\texttt{Db}(G))\cup\{\{ 2h(v), h(v)+\vec{s}\}\}$, then~$G'$ is homeomorphic to~$H$. 
    
    In the case that there is no vertex of degree one in $H$, let the edge $e=\{u,v\}\in E(H)$ be such that $H'=H\setminus e$ is connected. As before, there exist $G\subset\text{Hyp}_d$ homeomorphic to $H'$, so consider a homeomorphism $h:H'\mapsto G$. By the same logic as above, there is a
    neighbour  $\vec{s}_v$ of $h(v)$ in $\Z^d$  (respectively, a neighbour $\vec{s}_u$ of $h(u)$) so that $\vec{s}_v+h(v)\notin S(\texttt{Db}(G))$ and hence $\{ \vec{s}_v+h(v),2h(v)\}\notin B(\texttt{Db}(G))$ 
    (respectively $\vec{s}_u+h(u)\notin S(\texttt{Db}(G))$ and $\{\vec{s}_u+h(u),2h(u)\}\notin B(\texttt{Db}(G))$. Since the two sites $\vec{s}_v+h(v),\vec{s}_u+h(u)\in\Z^d$ both have exactly one odd coordinate and the dimension is at least three, we claim there exists a path between them where all sites but the endpoints have at least two odd coordinates, 
    therefore avoiding~$\texttt{Db}(G)$. 
    To see that our claim holds, suppose WLOG that the odd coordinate of each of $\vec{s}_v+h(v)$ and $\vec{s}_u+h(u)$ is the first or second. Let $\vec{t}_v$ 
    be a site that is two bonds away from $\vec{s}_v+h(v)$ 
    and whose first three coordinates are odd, and let $P_v$ be a two-step path from $\vec{s}_v+h(v)$ to $\vec{t}_v$.  Similarly, let $P_u$ be a two-step path from $\vec{s}_u+h(u)$
    to a site $\vec{t}_u$ whose first three coordinates are odd.  Next, let $W$ be the following path from $\vec{t}_v$ to $\vec{t}_u$:
    For $i=1,\ldots,d$ in order, perform a straight walk in the lattice that changes the $i^{th}$ coordinate
    from that of $\vec{t}_v$ to that of $\vec{t}_u$. 
    Then $W$ avoids all sites with only one odd coordinate.
    The subgraph $W\cup P_v\cup P_u$ may not be a path (perhaps $W$ contains the middle site of $P_v$ or $P_u$), but it is connected, so it certainly contains a path from $\vec{s}_v+h(v)$ to $\vec{s}_u+h(u)$ that avoids $\texttt{Db}(G)$. 
    Let $G'$ be the result of adding that path and the two bonds $\{\vec{s}_u+h(u),2h(u)\},\{ \vec{s}_v+h(v),2h(v)\}$ to $\texttt{Db}(G)$. Then $H$ is homeomorphic to $G'$. Thus the inductive step is complete and the result follows by induction.
\hfill  $\Box$

\begin{lemma}\label{lem-even_odd}
    Let $d\geq2$ and let $H$ be a multigraph with loops for which an embedding~$G\subset\text{Hyp}_d$ exists. Then there always exist embeddings~$G$ with an even number of bonds, and there exist $G$ with an odd number of bonds if and only if~$H$ does not contain an Eulerian cycle. 
\end{lemma}

\noindent
\textbf{Proof:}  
    Let $H$ have an Eulerian cycle and let $G\subset\text{Hyp}_d$ be an arbitrary animal of homeomorphism type $H$. Then there is also an Eulerian cycle in~$G$, which has an even number of steps since $\text{Hyp}_d$ is bipartite. Thus, any animal that has a homeomorphism type with an Eulerian cycle has an even number of bonds. 

    Now suppose $H$ has no Eulerian cycle, and choose an animal $G$ of homeomorphism type~$H$ by hypothesis. The animal $\texttt{Db}(G)$ has an even number of bonds, so it only remains to find an embedding of~$H$ with an odd number of edges. Since~$\texttt{DB}(G)$ has no Eulerian cycle, there is a site~$\vec{v}$ of odd degree. By reflecting and rotating~$\texttt{DB}(G)$ if necessary, we may assume $\vec{v} - \vec{e}_1\notin S(\texttt{Db}(G))$ and $\vec{v} + \vec{e}_1\in S(\texttt{Db}(G))$. The sites adjacent to~$\vec{v}$ in $\texttt{Db}(G)$ other than~$\vec{v}+\vec{e}_1$ are~$\vec{u}_1, \cdots, \vec{u}_k$ for an even~$0\leq k\leq 2d-2$. Let~$G'$ be the animal with sites and bonds defined as follows. 
    \begin{eqnarray*}
    S(G') & =& S(\texttt{Db}(G))\cup\{\vec{v} - \vec{e}_1\}\cup\{ \vec{u}_1-\vec{e}_1,\cdots, \vec{u}_k-\vec{e}_1\}
    \\
    B(G')& =& \bigl[B(\texttt{Db}(G))\cup\{\vec{v},\vec{v}-\vec{e}_1\}  \bigr.
       \\
        & & \hspace{12mm}
         \left. \cup\bigl\{\{\vec{v}-\vec{e}_1,\vec{u}_i-\vec{e}_1\}, \{\vec{u}_i-\vec{e}_1,\vec{u}_i\}:1\leq i\leq k\bigr\}\right] 
         \\
         & & \hspace{20mm} \setminus \bigl\{\{\vec{v},\vec{u}_i\}:1\leq i\leq k\bigr\}
    \end{eqnarray*}
    For all $1\leq i\leq k$ the site $\vec{u}_i-\vec{e}_1\notin S(\texttt{Db}(G)$ since it has two odd coordinates. Therefore $G'$ has $|B(\texttt{Db}(G))|+\deg \vec{v}$ bonds, which is an odd number. The effect of this construction is to ``pull back'' a site of odd degree in such a way that it adds an odd number of bonds. It is illustrated in Figure~\ref{fig-construction_for_odd}. 
\hfill  $\Box$

\medskip

\setlength{\unitlength}{1.0mm}
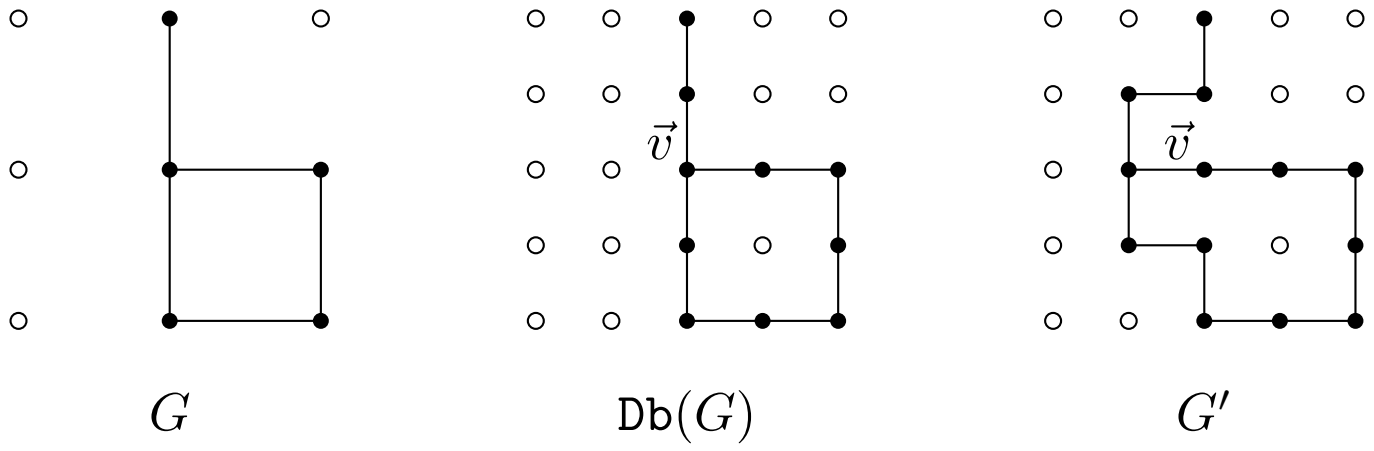
\begin{figure}[h]
\begin{center}
    \begin{tabular}{c  c  c}
        \begin{picture}(30,23)
            \put(15,3){\line(0,1){20}}
            \put(15,3){\line(1,0){10}}
            \put(15,13){\line(1,0){10}}
            \put(25,3){\line(0,1){10}}
            \multiput(5,3)(0,10){3}{\circle{1.2}}
            \multiput(15,3)(0,10){3}{\circle*{1.2}}
            \multiput(25,3)(0,10){2}{\circle*{1.2}}
            \put(25,23){\circle{1.2}}
        \end{picture} & 
        \begin{picture}(30,23)
            \put(15,3){\line(0,1){20}}
            \put(15,3){\line(1,0){10}}
            \put(15,13){\line(1,0){10}}
            \put(25,3){\line(0,1){10}}
            \multiput(15,3)(0,5){5}{\circle*{1.2}}
            \multiput(25,3)(0,5){3}{\circle*{1.2}}
            \multiput(10,3)(0,5){5}{\circle{1.2}}
            \multiput(5,3)(0,5){5}{\circle{1.2}}
            \put(20,3){\circle*{1.2}}
            \put(20,13){\circle*{1.2}}
            \put(25,23){\circle{1.2}}
            \put(25,18){\circle{1.2}}
            \put(20,23){\circle{1.2}}
            \put(20,18){\circle{1.2}}
            \put(20,8){\circle{1.2}}
            \put(12.3,13.7){$\vec{v}$}
        \end{picture} & 
        \begin{picture}(30,23)
            \put(15,3){\line(0,1){5}}
            \put(15,18){\line(0,1){5}}
            \put(10,8){\line(0,1){10}}
            \put(10,13){\line(1,0){15}}
            \put(10,18){\line(1,0){5}}
            \put(10,8){\line(1,0){5}}
            \put(15,3){\line(1,0){10}}
            \put(25,3){\line(0,1){10}}
            \multiput(15,3)(0,5){5}{\circle*{1.2}}
            \multiput(25,3)(0,5){3}{\circle*{1.2}}
            \multiput(10,3)(0,20){2}{\circle{1.2}}
            \multiput(10,8)(0,5){3}{\circle*{1.2}}
            \multiput(5,3)(0,5){5}{\circle{1.2}}
            \put(20,3){\circle*{1.2}}
            \put(20,13){\circle*{1.2}}
            \put(25,23){\circle{1.2}}
            \put(25,18){\circle{1.2}}
            \put(20,23){\circle{1.2}}
            \put(20,18){\circle{1.2}}
            \put(20,8){\circle{1.2}}
            \put(12.3,13.7){$\vec{v}$}
        \end{picture}\\
        $G$ & $\texttt{Db}(G)$ & $G'$\\
    \end{tabular}
\end{center}
\caption{\label{fig-construction_for_odd} The three steps in the construction of Lemma~\ref{lem-even_odd} applied to an embedding of the connected graph with two vertices and a loop. Solid dots represent sites in each respective animal, and lines represented the bonds of each. The vertex $\vec{v}$ is as chosen in the proof of Lemma~\ref{lem-even_odd}. }
\end{figure}

\begin{proposition}\label{prop-homeo_gc}
    Let $H$ be an element of $\mathcal{H}_d$ that is planar if $d=2$ but otherwise unrestricted. 
    Let $\mathcal{G}_N=|A^*_{2N+X}[H]|$. 
    If $H$ has an Eulerian cycle then $\lim_{N\to\infty}(\mathcal{G}_N)^{1/N}=\mu^2$ when $X=0$
    (and the limit is trivially 0 when $X=1$). If $H$ has no Eulerian cycle, $\lim_{N\to\infty}(\mathcal{G}_N)^{1/N}=\mu^2$ regardless of whether $X=1\text{ or }0$. 
\end{proposition}

\noindent
\textbf{Proof:}  
    We will bound the limits above and below. For the upper bound, let $\varepsilon>0$ be arbitrary. 
    By Equation (\ref{eq.wbar}), there is a constant $M$ so that $\overline{w}_M\leq M(\mu+\varepsilon)^N$ for all $N$. If $H$ has $k$ edges, then any $G\in A_N[H]$ has $k$ branches. We conclude, 
    \begin{align*}
    \mathcal{G}_N \; & \leq\sum_{\ell_1+\cdots+\ell_k=2N+X}\; \prod_{i=1}^k\overline{w}_{\ell_i}\\
    &\leq \; (2N)^k \,M^k \,(\mu+\varepsilon)^{2N+1}
    \\
    \implies{}\limsup_{N\to\infty}\;(\mathcal{G}_N)^{1/N}\; &\leq \; (\mu+\varepsilon)^2.
    \end{align*}
    Since $\varepsilon$ was arbitrary, it follows that the limit supremum is at most $\mu^2$. 
    
    For the lower bound, we first use the preceding lemmas to choose an $N_0$ for which $C_{N_0}$ is nonempty. If $d>2$ then Lemma~\ref{lem-all_homeotopies_are_embeddable} provides an embedding $G$ of $H$. If $d=2$ and $H$ is planar, the construction given in the proof of Theorem~2 of Reference~\cite{V81} also provides an embedding. The construction given there is similar to the one in Lemma~\ref{lem-all_homeotopies_are_embeddable}, except that care is given to ``go around" the branches attached in previous steps. In either case, let $G'$ be an embedding of $H$. By the existence of $G'$ and Lemma~\ref{lem-even_odd} we thus have a $G\in C^*_{N_0}$ for some~$N_0$. Translating, we may assume the lexicographically least site of $G$ is $\vec 0$. We have two cases. 

    If the origin has degree one in $G$, then attaching a path to it gives a subdivision of $G$. Let $B$ be an $2N$-step bridge with lexicographically greatest site~$\vec{s}$. Then $B\cup(G+\vec{s})\in C^*_{N_0+N}$. Since there are $b_{2N}$ choices for $B$, $\mathcal{G}_{N+N_0}\ge b_{2N}$ in this case. 
    
    If on the other hand the degree of $\vec 0$ is greater than one, then there is a $k\ge2$ such that $G$ contains the bond $\{\vec0,\vec e_k\}$. Let $Q_k[2N]$ be the set of $2N$-step SAPs lying in the half-space $x_1\le0$ and containing the bond $\{\vec 0, \vec e_k\}$. By Equation (3.2.4) of~\cite{MS}, $|Q_k[2N]|\geq q_{2N}/(d-1)$. For every $P\in Q_k[2N]$, define a new animal $G'$ by
    \[
    G'=G\cup(P-\vec e_1)\cup\left\{\{\vec0,-\vec e_1\},\{\vec e_k,\vec e_k-\vec e_1\}\right\}\setminus\left\{\{\vec 0,\vec e_k\},\{-\vec e_1,\vec e_k-\vec e_1\}\right\}. 
    \]
    Note that the two added bonds and the two deleted bonds form a unit square. Observe that $G$ is contained in the half-space $x_1\ge0$ while $P-\vec e_1$ is contained in the half-space $x_1\leq -1$. It is not hard to see that $G'$ contains $2N+2N_0+X$ bonds and is homeomorphic to $G$. 
    
    Finally, let $G''$ be the translate of $G'$ whose lexicographically smallest site is the origin. Observe that given $G''$, there is a unique integer $w$ such that the half-space $x_1\le w$ contains exactly $2N$ sites of $G''$. These sites and the bonds connecting them in $G''$ are a translation of $P$ without the bond $\{\vec 0,\vec e_k\}$. Thus the map $P\mapsto G''$ is an injection. We conclude that $\mathcal{G}_{N+N_0}\geq q_{2N}/(d-1)$ in the second case. 
    
    Since $\lim_{N\to\infty} (q_{2N})^{1/2N}=\lim_{N\to\infty} (b_N)^{1/N}=\mu$, the desired lower bound follows in either case upon taking $N$-th roots and letting~$N$ tend to~$\infty$.

\hfill  $\Box$

\medskip

Proposition~\ref{prop-homeo_patt} could be proved as a corollary to Proposition~\ref{prop-common_oN} in Section \ref{sec-oNbranches}. We give the following proof as well for its virtue of being significantly simpler. 
A related result is Theorem 4.3 of \cite{SSW92}, which says that embeddings of a given graph with no occurrences of a pattern are exponentially rare; this weaker result in turn admits an even simpler proof.

\begin{proposition}\label{prop-homeo_patt}
    Let $H$, $X$, and $\mathcal{G}_N$ satisfy the same hypotheses as in Proposition~\ref{prop-homeo_gc}. For any pattern that is proper for SAWs of the form
    $P=(W,\emptyset)$ there exists an $\varepsilon>0$ so that 
    \[
    \limsup_{N\to\infty}\sqrt[n]{\mathcal{G}_N[\leq\varepsilon N;P]}<\mu^2. 
    \]
\end{proposition}

\noindent
\textbf{Proof:}  
    Let $m=|E(H)|$. Let $\overline{w}_N[<k;P]$ {be the number of IntSAWs that start at the origin and have fewer than $k$ occurrences of $P$. By Theorem~\ref{thm-patt1}(b) there is an $\varepsilon'$ so that 
    \[
    \limsup_{N\to\infty}\sqrt[N]{\overline{w}_N[<\varepsilon'N;P]}<\mu.
    \] 
    Therefore there are $\delta,M>0$ such that, 
    \begin{equation}
    \label{eq.SAPs_SAWs}
    \overline{w}_N[<\varepsilon'N;P]<M\left(\mu-\delta\right)^N\text{ for all }N. 
    \end{equation}
    Similarly, we choose a constant $L>M>0$ so that
    \begin{equation}
    \label{eq.SAPs_SAWs2}
    \overline{w}_N<L\left(\mu+\frac{\delta}{m}\right)^N\text{ for all }N. 
    \end{equation}
    Fix an order $e_1,\cdots,e_m$ of the edges of $H$, and arbitrarily choose a direction for each $e_i$. For every $G$ the homeomorphism $h$ gives an $m$-tuple of intSAWs $h(e_1),\cdots,h(e_m)$ that start at the origin. The incidence data allows the reconstruction of $G$ from any $m$-tuple obtained in that way. 
    Thus, summing over all possible branch lengths gives the following bound. 
    \begin{equation}
    \label{eq.branch_decon}
        \mathcal{G}_N\le\sum_{b_1+\cdots+ b_m=2N+X}\left(\prod_{i=1}^m\overline{w}_{b_i}\right)
    \end{equation}
    Letting $\varepsilon=2\varepsilon'/m$ yields the following refinement of Equation~(\ref{eq.branch_decon}). 
    In each term of the following sum, $j$ is the (smallest) index such that $b_j=\max\{b_1,\ldots,b_m\}$, hence $b_j\geq 2N/m$.  Since $\varepsilon N\leq \varepsilon' b_j$, that branch contains at most $\varepsilon'b_j$ translates of $P$.
    \begin{equation}
    \label{eq.branch_decon_no_patts}
    \begin{split}
        \mathcal{G}_N[<\varepsilon N;P]&\le\sum_{b_1+\cdots+ b_m=2N+X}\left(\overline{w}_{b_j}[<\varepsilon'b_j;P]\prod_{\substack{i=1,\cdots,m\\i\neq j}}\overline{w}_{b_i}\right)\\
        &\le\sum_{b_1+\cdots+ b_m=2N+X}M(\mu-\delta)^{b_j}L^{m-1}\left(\mu+\frac{\delta}{m}\right)^{2N+X-b_j}\\
        &\le ML^{m-1}(2N+X)^m(\mu-\delta)^{\frac{2N}{m}}\left(\mu+\frac{\delta}{m}\right)^{2N+X-\frac{2N}{m}}
    \end{split}
    \end{equation}
    Finally we take $n$-th roots, let $n\to\infty$, and apply the AM-GM inequality. 
    \begin{equation}
        \begin{split}
            \limsup_{N\to\infty}\sqrt[N]{\mathcal{G}_N[\leq\varepsilon N;K]}&\le\left((\mu-\delta)\left(\mu+\frac{\delta}{m}\right)^{(m-1)}\right)^\frac{2}{m}\\
            &\le\left(\frac1m\left[(\mu-\delta)+(m-1)\left(\mu+\frac{\delta}{m}\right)\right]\right)^2\\
            &=\left(\mu-\frac{\delta}{m^2}\right)^2\\
            &<\mu^2
        \end{split}
    \end{equation}
\hfill  $\Box$

\bigskip
The next lemma proves property (CA6).  Although we could manage without  it in this section, we will need it for Corollary \ref{cor.NvsN+2} in the next section.

\begin{lemma}
   \label{lem.NvsN+2}
Let $H\in {\cal H}^d$.   Then $|A^*_{N+2}[H]| \,\geq \, |A^*_N[H]|$.  
\end{lemma}

\noindent
\textbf{Proof:}  Assume that $A^*_N[H]$ is nonempty (otherwise, the result is trivially true).  
It suffices to construct an injection $f:A^*_N[H] \rightarrow A^*_{N+2}[H]$.

For $G\in A^*_N[H]$, define $f(G)$ as follows.  

Let $\vec{v}$ be the lexicographically largest site of $G$.

If $\vec{v}$ has degree 1 in $G$, then let $f(G)$ be the union of $G$ with the two-step path from $\vec{v}$ to 
$\vec{v}+2\vec{e_1}$.  Observe that $f(G)$ has the same homeomorphism type as $G$, so $f(G)\in A^*_{N+2}[H]$.

If the degree of $\vec{v}$ in $G$ is greater than 1, then there is at least one $i\geq 2$ such that the edge from 
$\vec{v}$ to $\vec{v}-\vec{e}_i$ is in $G$.  Let $f(G)$ be the result of removing this edge from $G$ and adjoining the 
three-step walk from $\vec{v}$ to $\vec{v}+\vec{e}_1$ to $\vec{v}+\vec{e}_1-\vec{e}_i$ to $\vec{v}-\vec{e}_i$.
Observe that neither $\vec{v}+\vec{e}_1$ nor $\vec{v}+\vec{e}_1-\vec{e}_i$ is in $G$, by our choice of $\vec{v}$.
Therefore $f(G)\in A^*_{N+2}[H]$.

This completes the definition of $f:A^*_N[H] \rightarrow A^*_{N+2}[H]$.
To see that $f$ is injective, observe that the two lexicographically 
largest sites of $f(G)$ are the two sites in $f(G)$ that are not in $G$, and the next lexicographically largest site of $f(G)$
is the lexicographically largest site of $G$.  Hence one can determine $G$ from $f(G)$.
This completes the proof.
\hfill  $\Box$

\setlength{\unitlength}{0.8mm}
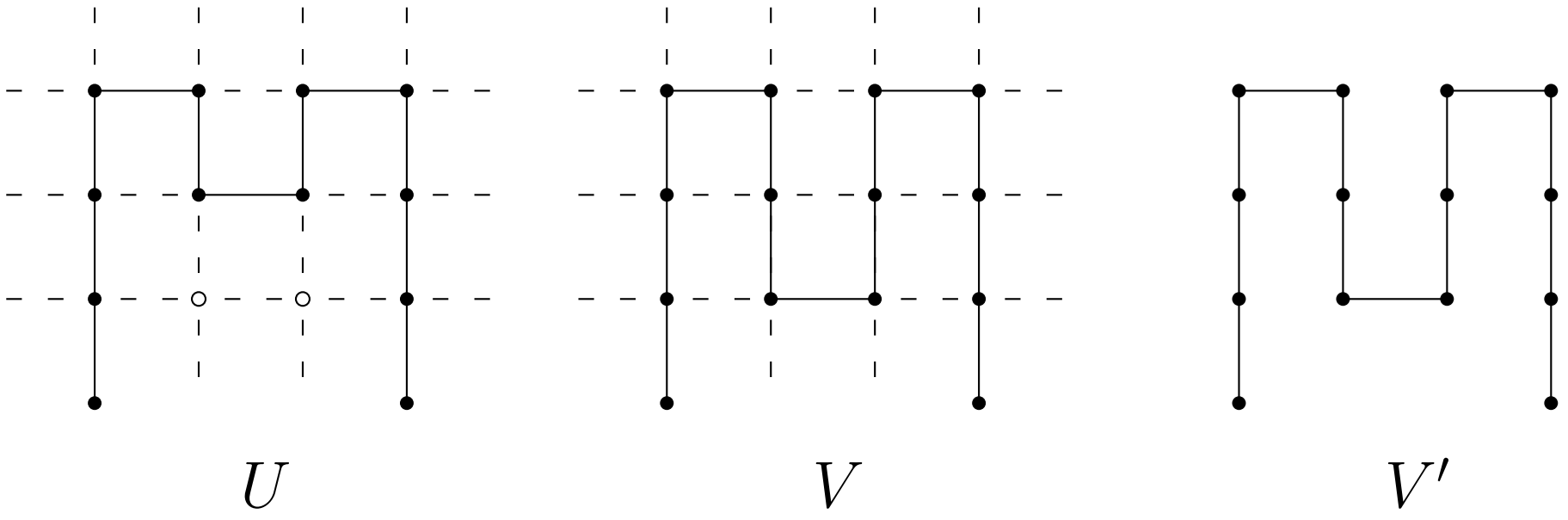
\begin{figure}[h]
\begin{center}
\begin{picture}(140,53)
\put(0,10){
\begin{picture}(40,43)
\put(0,0){\line(0,1){30}}
\put(30,0){\line(0,1){30}}
\put(0,30){\line(1,0){10}}
\put(10,20){\line(1,0){10}}
\put(10,20){\line(0,1){10}}
\put(20,20){\line(0,1){10}}
\put(20,30){\line(1,0){10}}
\multiput(0,0)(30,0){2}{\circle*{1.2}}
\multiput(0,10)(30,0){2}{\circle*{1.2}}
\multiput(0,20)(10,0){4}{\circle*{1.2}}
\multiput(0,30)(10,0){4}{\circle*{1.2}}
\multiput(10,10)(10,0){2}{\circle{1.5}}
\multiput(12.5,30)(4,0){2}{\line(1,0){1.5}}
\multiput(2.5,20)(4,0){2}{\line(1,0){1.5}}
\multiput(22.5,20)(4,0){2}{\line(1,0){1.5}}
\multiput(2.5,10)(4,0){2}{\line(1,0){1.5}}
\multiput(12.5,10)(4,0){2}{\line(1,0){1.5}}
\multiput(22.5,10)(4,0){2}{\line(1,0){1.5}}
%
\multiput(10,2.5)(0,4){2}{\line(0,1){1.5}}
\multiput(20,2.5)(0,4){2}{\line(0,1){1.5}}
\multiput(10,12.5)(0,4){2}{\line(0,1){1.5}}
\multiput(20,12.5)(0,4){2}{\line(0,1){1.5}}
\multiput(-8.5,10)(4,0){2}{\line(1,0){1.5}}
\multiput(-8.5,20)(4,0){2}{\line(1,0){1.5}}
\multiput(-8.5,30)(4,0){2}{\line(1,0){1.5}}
\multiput(32.5,10)(4,0){2}{\line(1,0){1.5}}
\multiput(32.5,20)(4,0){2}{\line(1,0){1.5}}
\multiput(32.5,30)(4,0){2}{\line(1,0){1.5}}
\multiput(0,32.5)(0,4){2}{\line(0,1){1.5}}
\multiput(10,32.5)(0,4){2}{\line(0,1){1.5}}
\multiput(20,32.5)(0,4){2}{\line(0,1){1.5}}
\multiput(30,32.5)(0,4){2}{\line(0,1){1.5}}
\put(14,-10){\Large $U$}
\end{picture}
}
\put(55,10){
\begin{picture}(40,43)
\put(0,0){\line(0,1){30}}
\put(30,0){\line(0,1){30}}
\put(0,30){\line(1,0){10}}
\put(10,10){\line(1,0){10}}
\put(10,10){\line(0,1){20}}
\put(20,10){\line(0,1){20}}
\put(20,30){\line(1,0){10}}
\multiput(0,0)(30,0){2}{\circle*{1.2}}
\multiput(0,10)(10,0){4}{\circle*{1.2}}
\multiput(0,20)(10,0){4}{\circle*{1.2}}
\multiput(0,30)(10,0){4}{\circle*{1.2}}
%
\multiput(12.5,30)(4,0){2}{\line(1,0){1.5}}
\multiput(2.5,20)(4,0){2}{\line(1,0){1.5}}
\multiput(22.5,20)(4,0){2}{\line(1,0){1.5}}
\multiput(2.5,10)(4,0){2}{\line(1,0){1.5}}
\multiput(12.5,20)(4,0){2}{\line(1,0){1.5}}
\multiput(22.5,10)(4,0){2}{\line(1,0){1.5}}
%
\multiput(10,2.5)(0,4){2}{\line(0,1){1.5}}
\multiput(20,2.5)(0,4){2}{\line(0,1){1.5}}
\multiput(10,12.5)(0,4){2}{\line(0,1){1.5}}
\multiput(20,12.5)(0,4){2}{\line(0,1){1.5}}
\multiput(-8.5,10)(4,0){2}{\line(1,0){1.5}}
\multiput(-8.5,20)(4,0){2}{\line(1,0){1.5}}
\multiput(-8.5,30)(4,0){2}{\line(1,0){1.5}}
\multiput(32.5,10)(4,0){2}{\line(1,0){1.5}}
\multiput(32.5,20)(4,0){2}{\line(1,0){1.5}}
\multiput(32.5,30)(4,0){2}{\line(1,0){1.5}}
\multiput(0,32.5)(0,4){2}{\line(0,1){1.5}}
\multiput(10,32.5)(0,4){2}{\line(0,1){1.5}}
\multiput(20,32.5)(0,4){2}{\line(0,1){1.5}}
\multiput(30,32.5)(0,4){2}{\line(0,1){1.5}}
\put(14,-10){\Large $V$}
\end{picture}
}
\put(110,10){
\begin{picture}(40,43)
\put(0,0){\line(0,1){30}}
\put(30,0){\line(0,1){30}}
\put(0,30){\line(1,0){10}}
\put(10,10){\line(1,0){10}}
\put(10,10){\line(0,1){20}}
\put(20,10){\line(0,1){20}}
\put(20,30){\line(1,0){10}}
\multiput(0,0)(30,0){2}{\circle*{1.2}}
\multiput(0,10)(10,0){4}{\circle*{1.2}}
\multiput(0,20)(10,0){4}{\circle*{1.2}}
\multiput(0,30)(10,0){4}{\circle*{1.2}}

\put(14,-10){\Large $V'$}
\end{picture}
}
\end{picture}
\end{center}
\caption{\label{fig-patternUVforH} 
Patterns $U$ and $V$ for the proof of Theorem \ref{thm-homeo_RLT}, drawn using the conventions of Figure \ref{fig-patternex1}. Notice that $V$ has no forbidden vertices.  For dimensions $d>2$,
every bond outside the plane that is incident on a non-endpoint site is also forbidden. The auxiliary pattern $V'$ has no forbidden region. }
%
\end{figure}

\bigskip

\noindent
\textbf{Proof of Theorem~\ref{thm-homeo_RLT}: }  
    Cluster axiom (CA1$'$) follows immediately by counting bonds. Proposition~\ref{prop-homeo_gc} guarantees that (CA3) holds whenever $X\neq1$ or $H$ has no Eulerian cycle. By Proposition~\ref{prop-homeo_patt} it follows that the proper pattern $V'$ from Figure~\ref{fig-patternUVforH} is common for $A_{2N+X}[H]$. Since animals homeomorphic to $H$ have a constant number of sites of degree greater than 2, it follows that at most a bounded number of occurrences of $V'$ are not occurrences of $V$, and thus we conclude $V$ is common by taking any smaller~$\varepsilon$. Together, $U$ and $V$ from Figure~\ref{fig-patternUVforH} satisfy all of the hypotheses of (CA5$'$) except that $U$ may not be common. By Lemma~\ref{lem-VcommonU} we infer that $U$ is common. 
    With Lemma~\ref{lem.NvsN+2} the hypotheses of Theorem~\ref{thm-rlt} are satisfied, so the proof is complete. Alternatively, we could have avoided the need to prove Lemma~\ref{lem.NvsN+2} by applying Theorem~\ref{thm-strong_RLT} instead.
\hfill  $\Box$

\medskip

As a corollary to Theorem~\ref{thm-homeo_RLT}, we can extend the results of 
Gaunt \emph{et al.} \cite{Ga84}
on $a(N,c;n_1,\ldots,n_{2d})$ described in Section \ref{subsec-intro}.  
Since there is a finite set $\{H_1, \cdots, H_k\}$ so that 
$a(N,c; n_3,\cdots,n_{2d})=\sum_{i=1}^k|A_N[H_i]|$, we get the following ratio limit's existence. 
\begin{equation}
\label{eq-WL}
\lim_{N\to\infty}\frac{a(N+2,c;n_3,\cdots,n_{2d})}{a(N,c;n_3,\cdots,n_{2d})}=\mu^2
\end{equation}
More generally, our methods give a ratio limit theorem for any finite collection of homeomorphism types (but see Theorem \ref{thm-RLTfail}).

\section{Animals with $o(N)$ branch points} 
   \label{sec-oNbranches}

In this section, we consider lattice animals in the $d$-dimensional hypercubic lattice Hyp$_d$  (with all weights 1).  We define a branch point to be a vertex of degree greater than 2.
We shall look at $N$-site animals with $o(N)$ branch points, defined more formally as follows. 

In this section, we shall count animals by sites, rather than by bonds as we did in Section 
\ref{sec:fixedhomeo}.  Accordingly, our notation for sets of animals will be slightly different. 
For positive integers $N$ and $M$, we define $A^o[N,\leq M]$ to be the set of $N$-site lattice animals in Hyp$_d$ whose lexicographically smallest site is 
the origin and having at most $M$ branch points.  
Let $g$ be a function from $\mathbb{N}$ to $\mathbb{N}$ such that $g(N)=o(N)$, i.e.\  
$\lim_{N\rightarrow\infty}g(N)/N=0$.  This section proves two results about the set of 
clusters $A_N^o[N,\leq g(N)]$:  
\begin{itemize}
    \item the growth constant exists and equals $\mu$,
the growth constant for SAWs (Theorem \ref{thm-oNmu}), and 
\item if $g$ is non-decreasing and tends to infinity, then the Ratio Limit Theorem does NOT hold for this class (Theorem \ref{thm-RLTfail}).
\end{itemize}

Recall from Section \ref{subsec-graphdefs} that the set of graphs $\mathcal{H}_d$
is the set of possible homeomorphism types for bond animals in Hyp$_d$.

For $H\in \mathcal{H}_d$, let $A^{o}_N[H]$ be the set of lattice animals with $N$ vertices 
in Hyp$_d$ of homeomorphism type $H$, and whose lexicographically smallest site is the origin.
And let $A^{\times}_N[H]$ be the set of lattice animals with $N$ vertices 
in Hyp$_d$ of homeomorphism type $H$, and containing the origin as a vertex with degree not equal to 2.
Then $|A^o_N[H]| \,\leq \, |A_N^{\times}[H]|  \,\leq \, N \,|A^o_N[H]|$.

\subsection{The growth constant}
    \label{sec-oNgrowth}

In this section we prove that the growth constant of $A_N^o[N,\leq g(N)]$ exists and equals $\mu$ (Theorem \ref{thm-oNmu}).
An important idea behind the proof is the Breadth First Search (BFS) of edges of $H$, which can be described as follows.

\begin{verse}
\hspace{-4mm} ALGORITHM BFS
\\
Given a graph  $H=(V,E)$ in $\mathcal{H}_d$ and  a vertex $w\in V$:
\\
Initially, let $V^{\dag}=\{w\}$, $V^{\dag\dag}=\emptyset$, and $E^{\dag}=\emptyset$.
\\
(Think of $V^{\dag}$ as the vertices ready to be scanned, $V^{\dag\dag}$ as the vertices already scanned, and 
$E^{\dag}$ as the edges already observed.)
\\
While $E^{\dag}\neq E$, do the following:
\\
\quad 
Among all the vertices currently in $V^{\dag}$, let $u$ be the one that was added to $V^{\dag}$ earliest.
\\
\quad  Let $e[1],\ldots,e[r]$ be the edges of $E\setminus E^{\dag}$ that are incident on $u$ (in arbitrary order).
\\
\quad  For $i=1,\ldots,r$, do the following:
\\
\qquad  \quad Add $e[i]$ to $E^{\dag}$.
\\
\qquad  \quad Call $u$ the \textit{head} of $e[i]$, and call the other endpoint of $e[i]$ 
\\
\qquad \qquad the \textit{tail} of $e[i]$. (If $e[i]$ is a loop, 
then the tail is also $u$.)
\\
\qquad \quad Let $x$ be the tail of $e[i]$.
\\
\qquad \quad If $x$ is not already in $V^{\dag}\cup V^{\dag\dag}$, then add $x$ to $V^{\dag}$. 
\\
\quad  [end For]
\\
\quad   Remove $u$ from $V^{\dag}$ and add $u$ to $V^{\dag\dag}$.
\\
\,[end While]
\\
Label the edges $e_1,e_2,\ldots,e_{|E|}$ in the order in which they were added to $E^{\dag}$.
\\
Label the vertices $v_1,v_2,\ldots,v_{|V|}$ in the order in which they were added to $V^{\dag}$.
\\
For $j=1,\ldots,|V|$, let $r(j)$ be the value of $r$ (the number of edges in $E\setminus E^{\dag}$ incident on $u$) 
at the iteration when $u$ had the value $v_j$.
\end{verse}

Since $H$ is connected, we see that when Algorithm BFS terminates we have $E^{\dag}=E$ and $V^{\dag\dag}=V$.
Observe also that $r(1)\in [1,2d]$ and  $r(j)\in [0,2d-1]$ for $j\geq 2$.

In theory, we run Algorithm BFS once for each $H=(V,E)\in {\cal H}_d$ and each $w\in V$, and save the results.
 
Recall the definition of IntSAW and branch from Definition \ref{def-branch}.
%
For $G\in A^{\times}_N[H]$ with $H=(V,E)$, there is a homeomorphism $\Phi$ mapping $E$ 
to the branches of $G$ and $V$ to those vertices of $G$ with degree not equal to 2. 
Let $w_0$ be the vertex of $H$ that is mapped to the origin, and let $e_1,e_2,\ldots$ and $v_1,v_2,\ldots$ be the orderings
of the edges and vertices of $H$ derived from Algorithm BFS with initial vertex $w=w_0$. 
Let $\Phi(e_i)$ be the branch of $G$ corresponding to the edge $e_i$ of $H$, oriented so 
that its initial site is the image of the head of $e_i$ in 
Algorithm BFS (we know which end of $e_i$ is the head because it appears earlier in the list $v_1,\ldots,v_{|V|}$
than the tail).
Let $\beta_i$ be the translation of $\Phi(e_i)$ whose  initial site is the origin.  


We claim that the list of IntSAWs  $\beta_1,\ldots,\beta_{|E|}$ and the list of numbers $r(1),\ldots,r(|V|)$ together determine $G$ 
(and hence $H$).
Here is the algorithm to \underline{C}onstruct $G$.  (We use an arrow \,$\vec{\cdot}$\, to denote vectors in $\mathbb{R}^d$.)
The idea is that Algorithm C grows $G$ as it mimics the labelling procedure of Algorithm BFS.
 
\begin{verse}
\hspace{-4mm} ALGORITHM C
\\
Given a list of IntSAWs $\beta_1,\ldots,\beta_m$ (all starting at the origin) and 
a list of integers  $r(1)\in [1,2d]$, $r(2),\ldots,r(n)\in [0,2d{-}1]$:
\\
Initially, let $i=0$,   $\vec{V}^{\dag}=\{\vec{0}\}$, $\vec{V}^{\dag\dag}=\emptyset$, and $A^{\dag}=\emptyset$.
\\
For $j=1,\ldots,n$, do the following:
\\
Among all the lattice sites currently in $\vec{V}^{\dag}$, let $\vec{u}$ be the one that was added to $\vec{V}^{\dag}$ earliest.
\\
\quad If $r(j)>0$, then do the following for $k=1,\ldots,r(j)$:  
\\
\qquad\quad $i \leftarrow i+1$
\\  
\qquad\quad $A^{\dag}\,\leftarrow \,A^{\dag}\cup (\beta_{i}+\vec{u})$ (i.e., add the translated SAW $\beta_i+\vec{u}$ 
\\
\qquad \qquad to $A^{\dag}$)
\\
\qquad\quad Let $\vec{x}$ be the tail of the translated SAW $\beta_i+\vec{u}$
\\
\qquad \quad If $\vec{x}\not\in \vec{V}^{\dag} \cup V^{\dag\dag}$, 
then add $\vec{x}$ to $\vec{V}^{\dag}$
\\
\qquad  [end $k$ loop, end If]
\\
\quad  Remove $\vec{u}$ from $\vec{V}^{\dag}$ and add $\vec{u}$ to $\vec{V}^{\dag\dag}$
\\
\,[end $j$ loop]
\end{verse}

If the input of $\beta_i$'s and $r(j)$'s was derived from a lattice animal $G$ using the method with $\Phi$ 
described above, then Algorithm C
will terminate with $A^{\dag}$ equal to $G$.  (Otherwise, the algorithm is not guaranteed to terminate with a lattice animal.  For example, things can 
go wrong if $\sum_{j=1}^nr(j)\neq m$, or if $\vec{V}^{\dag}$ is empty too early.)

\bigskip
Similarly to our definition of  $A^o[N,\leq M]$, 
let $A^{\times}[N,\leq M]$ be the set of $N$-site lattice animals in Hyp$_d$ having at most $M$ branch points and containing  
the origin as a site of degree not equal to 2.

Here is the main result of this subsection.

\begin{theorem}   
      \label{thm-oNmu}
Let $\{g(N):N\geq 1\}$ be a sequence of nonnegative integers 
such that $g(N)=o(N)$. 
Then $\lim_{N\rightarrow\infty}| A^o[N,\leq g(N)]|^{1/N}$ equals $\mu$, the growth constant of self-avoiding walks.
\end{theorem}

The proof requires the following elementary lemma.

\begin{lemma}
   \label{lem-binco}
Let $a_N$ be a sequence of positive integers that is $o(N)$.
Then $\lim_{N\rightarrow\infty}\binom{N+a_N}{a_N}^{1/N} \,=\,1$.
\end{lemma}

\noindent
\textbf{Proof:}  By choosing one term from the binomial expansion of $(N+a)^{N+a}$, we find
$\binom{N+a}{a} N^N\,a^a\,\leq \,(N+a)^{N+a}$.  Therefore
\[   1  \;\leq \;   \binom{N+a_N}{a_N}  \;\leq \;  \left( \frac{N+a_N}{N}\right)^N   \left(   1+\frac{N}{a_N}\right)^{a_N}.
\]
The lemma follows upon taking $N^{th}$ roots and using the result from calculus that 
$\lim_{x\rightarrow\infty}(1+x)^{1/x}\,=\,1$.
\hfill $\Box$

\bigskip
\noindent
\textbf{Proof of Theorem \ref{thm-oNmu}:}  
Since $A^o[N,\leq g(N)]$ contains all $N$-step SAWs, it suffices to show  
$\limsup_{N\rightarrow\infty}| A^o[N,\leq g(N)]|^{1/N} \,\leq\, \mu+\epsilon$ for every positive $\epsilon$.

Let $\epsilon>0$.  By Equation (\ref{eq.wbar}), there is a constant $K\geq 1$ such that $\overline{w}_{\ell}\leq K(\mu+\epsilon)^{\ell}$ for all $\ell\geq 1$.

Observe that any animal in $A^o[N,\leq M]$ has at most $N+dM$ edges (using the fact that the number of edges equals half 
the sum of the degrees).

Suppose $N\geq dM$.  The discussion of Algorithms BFS and C show that
there is an injection from $A^{\times}[N,\leq M]$ into the set of lists $\beta_1,\ldots,\beta_m,r(1),\ldots,r(n)$ such that 
$n\leq M$, $m\leq dM$, $r(1)\in \{1,\ldots,2d\}$, $r(j)\in\{0,1,\ldots,2d{-}1\}$ for $j=2,\ldots,n$, 
and the $\beta_i$'s are IntSAWs (starting at $\vec{0}$) whose lengths add up to at most $N+dM$.  Thus
\begin{eqnarray}
   \nonumber
   |A^o[N,\leq M]|  & \leq & |A^{\times}[N,\leq M]|
     \\
     \nonumber
      & \leq & \sum_{n=1}^M \sum_{m=1}^{dM} \sum_{\substack{    \ell_1,\ldots,\ell_m\geq 1 \\  \ell_1+\cdots+\ell_m\leq N+dM } }
        \left(\prod_{i=1}^m \overline{w}_{\ell_i} \right)  \,(2d)^n
        \\
        \nonumber
    & \leq & \sum_{n=1}^M \sum_{m=1}^{dM}  \sum_{\substack{    \ell_1,\ldots,\ell_m\geq 1 \\  \ell_1+\cdots+\ell_m\leq N+dM } } 
        \left(\prod_{i=1}^m K(\mu+\epsilon)^{\ell_i} \right)  \,(2d)^M  
        \\
              \nonumber
    & \leq  & M \sum_{m=1}^{dM}  
       \binom{N+dM}{m} K^m\,(\mu+\epsilon)^{N+dM}  \,(2d)^M  
        \\
            \nonumber
    & \leq &   dM^2 \binom{N+dM}{dM }
         K^{dM}  (\mu+\epsilon)^{N+dM}   \,(2d)^M              
\end{eqnarray}
(we used the bound $N\geq dM$ in the final step).
Replacing $M$ by $g(N)$ and using Lemma \ref{lem-binco},
it follows that $\limsup_{N\rightarrow\infty}| A^o[N,\leq g(N)]|^{1/N} \,\leq\, \mu+\epsilon$.
\hfill  $\Box$


\subsection{Failure of the Ratio Limit Theorem}
   \label{sec-RLTfail}

The goal of  this section is to  prove Theorem \ref{thm-RLTfail}, which says that the Ratio Limit Theorem is false for the clusters $A^o[N,\leq g(N)]$ when $g$ is 
$o(N)$
and satisfies $\lim_{N\rightarrow\infty}g(N)=\infty$. 
This will require some new definitions and auxiliary results.


\begin{definition}
   \label{def-sawtype}
A SAW-type pattern is a pattern of the form $U=(W,\widetilde{W})$ where $W$ is a SAW with distinct sites $w(0),w(1),\ldots,w(m)$ and 
bonds $\{w(i-1),w(i)\}$ for $i=1,\ldots,m$, and $\widetilde{W}$ is the set of bonds not in $W$ that have at least one endpoint in 
$\{w(1),\ldots,w(m-1)\}$.
\end{definition}

An example of a SAW-type pattern is given by the pattern $U=(W,\widetilde{W})$ in the left of Figure \ref{fig-RLTfail2} below.  
The nine vertices and eight solid lines shown in the figure correspond to $W$, with $w(0)$ and $w(8)$ each in a box.  If the lattice is
$\mathbb{Z}^2$, then the set $\widetilde{W}$ consists of 12 bonds (6 vertical and 6 horizontal); in $\mathbb{Z}^3$, $\widetilde{W}$ would have 26 bonds.
When we consider occurrence of a SAW-type pattern $(W,\widetilde{W})$ in clusters that are sets of SAWs (or IntSAWs), the set $\widetilde{W}$ is redundant, in the 
sense that $(W+\vec{x},\widetilde{W}+\vec{x})$ occurs in a SAW $G$ if and only if $(W+\vec{x},\emptyset)$ occurs in $G$.  
Importantly, however, the set $\widetilde{W}$ is  \underline{not} redundant if the clusters are lattice animals.

\smallskip

For the following result, consider a SAW-type pattern $U=(W,\widetilde{W})$.  Let $B$ be a branch of a lattice animal $G$.
Viewing $B$ as an IntSAW, the occurrence of $U$ in $B$ always counts as an occurrence of $U$ in $G$,
since its occurrence cannot be negated by another branch passing through the forbidden set $\widetilde{W}$  (recall that two branches can only intersect at their endpoints).  
Thus we can count the occurrences of $U$ in $G$  by looking at each branch in isolation.
Proposition \ref{prop-common_oN} is an analogue of  Proposition \ref{prop-homeo_patt}, extending the case of fixed homeomorphism type to a case with an unbounded number of branch points. 

\begin{proposition}   
    \label{prop-common_oN}
Let $g$ be as in Theorem \ref{thm-oNmu}.   
Let $U=(W,\widetilde{W})$ be a proper SAW-type pattern for SAWs.  
Then $U$ is a common pattern for $A^o[N,\leq g(N)]$ (with unit weights).
\end{proposition}

\medskip
\noindent
\textbf{Proof:}
By the Pattern Theorem \ref{thm-patt1}, the proper pattern $U$  is common for IntSAWs (with unit weights).  
Let $\overline{w}_N[{\leq} k,U]$ be the number of $N$-step IntSAWs starting at the origin that have at most $k$ occurrences of $U$.
Choose $\epsilon>0$ and $\delta>0$ such that 
\[  \limsup_{N\rightarrow\infty} \left(\overline{w}_N[{\leq}2\epsilon N, U]\right)^{1/N}  \;< \;\mu-\delta.
\]
Therefore there is a constant $K_1>1$ such that 
\[     \overline{w}_N[{\leq}2\epsilon N, U]  \;\leq \;K_1(\mu-\delta)^N    \hspace{5mm}\hbox{for all }N\geq 1.
\]
Also, there is a constant $K_2>1$ such that 
\[   \overline{w}_N  \;\leq \;K_2(\mu+\delta)^N    \hspace{5mm}\hbox{for all }N\geq 1.
\]

Let $\mathcal{A}_N[{\leq}k,U]$ (respectively,  $\mathcal{A}^{\times}_N[{\leq}k,U]$) be the set of animals in 
$A^o[N,\leq g(N)]$ (respectively, $A^{\times}[N,\leq g(N)]$) that have at most $k$ occurrences of $U$.
Let $G\in \mathcal{A}_N[{\leq}\epsilon N,U]$.  Let the branches of $G$ be $\beta_1,\ldots,\beta_m$, let $\ell_i$ be the length
of $\beta_i$, and let $\tau_i$ be the number of occurrences of $U$ in $\beta_i$.  Now define the set $J\subseteq [m]$ by
\[   J  \;=\;  \{ i \,:  \, \tau_i < 2\epsilon \ell_i\}.
\]
Then 
\[    \epsilon N  \; \geq \;\sum_{i=1}^m  \tau_i   \;\geq  \;  \sum_{i\not\in J} 2\epsilon  \ell_i, 
\]
and hence
\begin{equation}
    \label{eq.sumells}
       \sum_{i\not \in J}\ell_i \;\leq \;  \frac{N}{2}  \,.
\end{equation}
This shows that for each $G$ in $\mathcal{A}_N[{\leq}\epsilon N,U]$, there is a $J\subseteq [m]$ such that 
Equation (\ref{eq.sumells}) holds and
\[     \tau_i  \,<  \,2\epsilon \ell_i   \hspace{5mm}\hbox{for all }i\in J.
\]

Recalling the proof of Theorem \ref{thm-oNmu}, we find that
\begin{eqnarray}
   \nonumber
  \lefteqn{ |\mathcal{A}_N[{\leq}\epsilon N,U]|    \;  \leq \;   |\mathcal{A}^{\times}_N[{\leq}\epsilon N,U]|  }
   \\
   \nonumber
   & \leq & \sum_{n=1}^{g(N)} \,\sum_{m=1}^{dg(N)}  \, \sum_{J\subseteq [m]} \,
     \sum_{\{\ell\}}
          \left(\prod_{i\in J} \overline{w}_{\ell_i}[{\leq}2\epsilon \ell_i,U] \right) 
           \left(\prod_{i\not\in J} \overline{w}_{\ell_i} \right)    \,(2d)^n   
\end{eqnarray}
where ``$\sum_{\{\ell\}}$'' denotes the sum over all integers  
$\ell_1,\ldots,\ell_m\geq 1$ such that  $\ell_1+\cdots+\ell_m\leq N+dg(N)$ and $\sum_{i\not\in J}\ell_i \leq N/2$.
Then, for $N\geq dg(N)$, we have
\begin{eqnarray}
   \nonumber
  \lefteqn{ |\mathcal{A}_N[{\leq}\epsilon N,U]|   }
   \\
       \nonumber
         & \leq & g(N) \sum_{m=1}^{dg(N)}    \sum_{J\subseteq [m]} 
          \sum_{\{\ell\}}   
       \left(\prod_{i\in J} K_1(\mu-\delta)^{\ell_i} \right) 
        \left(\prod_{i\not\in J} K_2(\mu+\delta)^{\ell_i} \right)  
         \,(2d)^{g(N)}
           \\
       \nonumber
         & \leq & g(N) \sum_{m=1}^{dg(N)}  \sum_{J\subseteq [m]} 
        \sum_{\{\ell\}}  
       \,  (K_1K_2)^{dg(N)} (\mu-\delta)^{\sum_{i\in J}\ell_i}   (\mu+\delta)^{\sum_{i\not\in J}\ell_i}   \,(2d)^{g(N)}
       \\
           \nonumber
         & \leq & g(N) \sum_{m=1}^{dg(N)}  \sum_{J\subseteq [m]} 
        \sum_{\{\ell\}}  
         \,(\mu-\delta)^{N+dg(N)-\sum_{i\not\in J}\ell_i}   (\mu+\delta)^{\sum_{i\not\in J}\ell_i}   \,(2dK_1K_2)^{dg(N)}
       \\      
                 \nonumber
         & = & g(N) \sum_{m=1}^{dg(N)}  \sum_{J\subseteq [m]} 
        \sum_{\{\ell\}}  
        \,  (\mu-\delta)^{N+dg(N)}    \left(\frac{\mu+\delta}{\mu-\delta}\right)^{\sum_{i\not\in J}\ell_i}   \,(2dK_1K_2)^{dg(N)}
       \\
       \nonumber
        & \leq & g(N)  \sum_{m=1}^{dg(N)}  2^m\, \binom{N+dg(N)}{m}
         (\mu-\delta)^{N+dg(N)}  \left(\frac{\mu+\delta}{\mu-\delta}\right)^{N/2}   (2dK_1K_2)^{dg(N)}
         \\
         \nonumber
        & \leq &  d\,g(N)^2   \binom{N+dg(N)}{dg(N)}
           (\mu-\delta)^{N+dg(N)}    \left(\frac{\mu+\delta}{\mu-\delta}\right)^{N/2}    (4dK_1K_2)^{dg(N)}.  
\end{eqnarray}    
Finally, using Lemma \ref{lem-binco}, it follows that
\[  \limsup_{N\rightarrow\infty}| \mathcal{A}[{\leq}\epsilon N,U]|^{1/N} \;\leq \;    (\mu-\delta)   \sqrt{\frac{\mu+\delta}{\mu-\delta}} 
         \;=\; \sqrt{\mu^2-\delta^2}   \;<\; \mu \,.  
\]
\hfill $\Box$



\bigskip

Let $A^o[N,=M] \,=\, A^o[N,\leq M] \setminus A^o[N,\leq M{-}1]$ be the set of $N$-site animals in Hyp$_d$ with
exactly $M$ sites of degree greater than 2, 
and whose lexicographically smallest site is the origin.

\medskip
The next result is a direct corollary of Lemma \ref{lem.NvsN+2}.  That lemma, and 
the observation about counting by bonds instead of sites near the beginning of Section \ref{sec:fixedhomeo}, immediately imply that
$|A^o_{N+2}[H]| \,\geq \, |A^o_N[H]|$, from which the rest of the corollary follows easily.

\begin{corollary}
   \label{cor.NvsN+2}
Let $N$ and $M$ be positive integers and let $H\in {\cal H}^d$.
Then $|A^o_{N+2}[H]| \,\geq \, |A^o_N[H]|$,  $|A^o[N{+}2,{=}M]| \,\geq \,|A^o[N,{=}M]|$, and $|A^o[N{+}2,\leq M]| \,\geq \,|A^o[N,\leq M]|$.
\end{corollary}

The idea behind the failure of the Ratio Limit Property for $A^o[N,\leq g(N)]$ is contained in the proof the next result, and is based on the patterns $U$ and $V$ in Figure \ref{fig-RLTfail2}.  
A typical $G$ in $A^o[N,\leq g(N)]$ has order $N$ copies of $U$ but far fewer (at most $g(N)$) copies of $V$.  If we change any of the $U$'s in $G$ to a $V$, that could violate the $g(N)$ constraint by one. The $g(N)$ constraint keeps the number of branch points unnaturally small, and 
increasing this constraint by just one would allow for a huge number of new clusters (order $N$ from a typical $G$, with an overcounting correction of only $g(N)+1$).  
A similar huge increase occurs when we increase $N$ by one when $g(N+1)>g(N)$.

\begin{proposition}
   \label{prop-RLTfail1}
Assume $g:\mathbb{N}\rightarrow [2,\infty)$ such that $g(N)\,=\,o(N)$.  Then
\[     \liminf_{N\rightarrow\infty} \frac{g(N)}{N} \,\frac{|A^o[N,\leq g(N)+1]|}{|A^o[N,\leq g(N)]|}   \,>\,0.
\]   
\end{proposition}

\noindent
\textbf{Proof:}  Let $U$ be the SAW-type pattern shown in the left of Figure \ref{fig-RLTfail2}.
By Proposition \ref{prop-common_oN}, we can choose positive $\epsilon$  such that 
$\limsup_{N\rightarrow\infty}|{\cal A}[{\leq}\epsilon N,U]|^{1/N}<\mu$.

\setlength{\unitlength}{1.2mm}
\begin{figure}[h]
\begin{center}
\begin{picture}(80,20)
\put(10,0){
\begin{picture}(20,20)
\put(0,0){\line(1,0){20}}
\put(0,0){\line(0,1){20}}
\put(0,20){\line(1,0){10}}
\put(10,10){\line(1,0){10}}
\put(10,10){\line(0,1){10}}
\put(20,10){\line(0,1){10}}
\multiput(0,0)(10,0){3}{\circle*{1}}
\multiput(0,10)(10,0){3}{\circle*{1}}
\multiput(0,20)(10,0){3}{\circle*{1}}
\put(19,-1){$\Box$}
\put(19,19){$\Box$}  
\end{picture}
}
\put(60,0){
\begin{picture}(20,20)
\put(0,0){\line(1,0){20}}
\put(0,0){\line(0,1){20}}
\put(0,20){\line(1,0){20}}
\put(0,10){\line(1,0){20}}
\multiput(0,0)(10,0){3}{\circle*{1}}
\multiput(0,10)(10,0){3}{\circle*{1}}
\multiput(0,20)(10,0){3}{\circle*{1}}
\put(19,-1){$\Box$}
\put(19,19){$\Box$}  
\end{picture}
}
\put(3,10){$U$}
\put(53,10){$V$}
\end{picture}
\end{center}
\caption{\label{fig-RLTfail2} 
Two patterns $U$ and $V$, each contained in the $(x_1,x_2)$ coordinate plane (i.e., $0=x_3=\cdots=x_d$) .  
Except for the sites in boxes, all of the other sites are required to
have no incident edges besides those shown in the figure.  In an animal that contains $U$ (which is a SAW-type pattern), 
the seven vertices with no box all have degree 2.   
In an animal that contains $V$, the seven vertices with no box consist of one vertex of degree 1, one of degree 3, and 
five of degree~2.}
\end{figure}
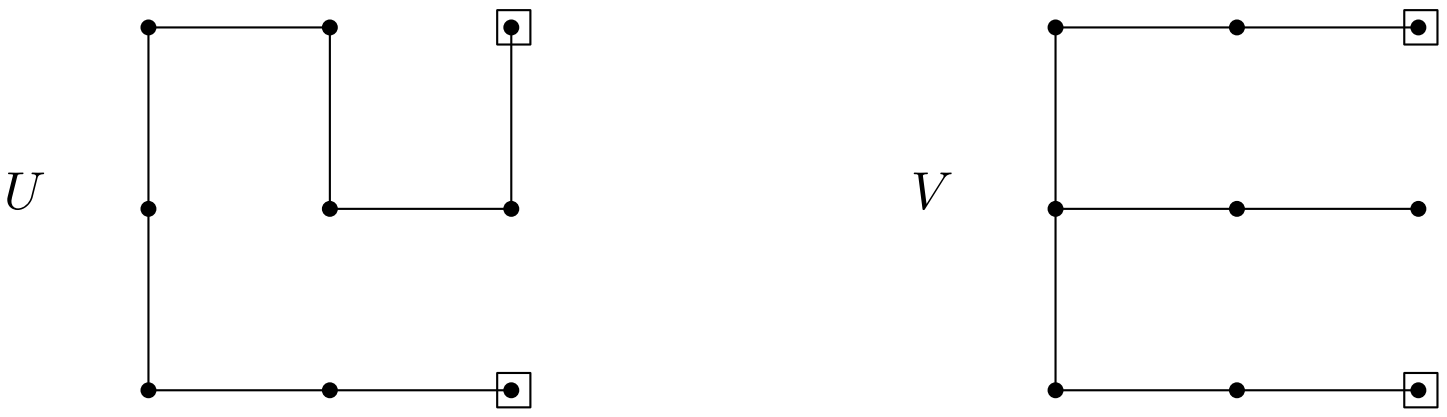

For positive integers $N$ and $k$, define
\[     A^{\Box}[N,{=}k]  \;:=\;     A^o[N,{=}k] \setminus {\cal A}_N[{\leq}\epsilon N,U]  \,,
\]
which is the set of $N$-site lattice animals that contain more than $\epsilon N$ occurrences of $U$ and have exactly
$k$ branch points, and whose lexicographically smallest site is the origin.  Similarly we define
\[     A^{\Box}[N,{\leq} k]  \;:=\;     A^o[N,{\leq} k] \setminus {\cal A}_N[{\leq} \epsilon N,U]  \,.
\]

For given $N$ and $k$, consider all the ordered pairs of animals $(G,\widehat{G})$ such that $G\in A^{\Box}[N,{=}k]$, 
$\widehat{G}\in A^{\Box}[N,{=}k+1]$, and $\widehat{G}$ is obtained from $G$ by replacing one occurrence of $U$ with $V$.
(Note that $G$ and $\widehat{G}$ have the same lexicographically smallest site.)
Let $\#$ be the number of such ordered pairs.  
On the one hand, since each such $G$ has at least $\epsilon N$ occurrences 
of $U$, we see that 
\begin{equation}
   \label{eq.sharplower}
      \#   \;\geq \;   |A^{\Box}[N,{=}k]| \,\epsilon N\,.
\end{equation}
On the other hand, since each occurrence of $V$ contains one vertex of degree greater than 2, an animal
in $A^{\Box}[N,{=}k+1]$ has at most $k+1$ occurrences of $V$.  This says that such a $\widehat{G}$ could be in a pair with
at most $k+1$ different animals $G$, i.e.
\begin{equation}
   \label{eq.sharpupper}
      \#   \;\leq \;   |A^{\Box}[N,{=}k{+}1]| \,(k+1)\,.
\end{equation}
Combining Equations (\ref{eq.sharplower})  and (\ref{eq.sharpupper}) shows that 
\[    |A^{\Box}[N,{=}k{+}1]|   \;\geq \;   \frac{\epsilon N}{k+1}  \,|A^{\Box}[N,{=}k]| \,,
\]
and hence
\begin{equation}
    \label{eq.Astargbd}
    |A^{\Box}[N,{\leq }g(N){+}1]|   \;\geq \;   \frac{\epsilon N}{g(N)+1}  \,|A^{\Box}[N,{\leq }g(N)]| \,.
\end{equation}

By Proposition \ref{prop-common_oN} and our choice of $\epsilon$, 
\[     \lim_{N\rightarrow\infty}  \frac{ |A^{\Box}[N,{\leq }g(N)]|}{|A^o[N,{\leq }g(N)]|}  \;=\; 1  \;=\;   
        \lim_{N\rightarrow\infty}  \frac{ |A^{\Box}[N,{\leq }g(N){+}1]|}{|A^o[N,{\leq }g(N){+}1]|}  
\]
(since $g(N)+1$ is also $o(N)$). 
Combining the above limit with Equation (\ref{eq.Astargbd}), we obtain
\[    \liminf_{N\rightarrow\infty} \frac{g(N)}{N} \,\frac{|A^o[N,\leq g(N)+1]|}{|A^o[N,\leq g(N)]|}  \;\geq \;  \epsilon \,,
\]
which proves the proposition.
\hfill   $\Box$

\bigskip

Proposition \ref{prop-RLTfail1} is the main ingredient that we need in order
to show that the general Ratio Limit Theorem for animals with $o(N)$ branches is false.
Indeed, we shall prove that for any function $g$ that increases to infinity slower than linearly, the Ratio Limit Property for
$|A^o[N,\leq g(N)]|$ fails spectacularly.

\begin{theorem}
   \label{thm-RLTfail}
Assume $g:\mathbb{N}\rightarrow \mathbb{N}$ 
satisfies
$\lim_{N\rightarrow \infty}g(N)\,=\, \infty$ and $g(N)\,=\,o(N)$.  
Then for any integer $\gamma\geq 1$,
\[    \limsup_{N\rightarrow\infty} \frac{|A^o[N+\gamma,\leq g(N+\gamma)]|}{|A^o[N,\leq g(N)]|} \;=\, +\infty.
\]
\end{theorem}

\noindent
\textbf{Proof:}   Fix $\gamma\geq 1$.
Let $S=\{N\in \mathbb{N}:  
g(N+2\gamma)
\geq g(N)+1\}$.   The set $S$ is infinite since 
 $\lim_{N\rightarrow \infty}g(N)\,=\, \infty$.

By Corollary \ref{cor.NvsN+2}
and the fact that $|A^o[N,{\leq} M]|$ is nondecreasing in $M$, we have
\begin{eqnarray*}
  \frac{|A^o[N,\leq g(N)+1]|}{|A^o[N,\leq g(N)]|}
    & \leq  & \frac{|A^o[N+2\gamma,\leq g(N+2\gamma)]|}{|A^o[N,\leq g(N)]|} 
\end{eqnarray*}
for each $N\in S$.
As   $N\rightarrow\infty$,  Proposition \ref{prop-RLTfail1} tells us that the left-hand side of the above inequality
tends to infinity.
Therefore, since $S$ is infinite, we conclude that the lim sup of the right-hand side is infinite.

Finally, write $\beta(m)=|A^o[m,\leq g(m)]|$ for each $m$.  Since we have proved that the lim sup of $\left( \frac{\beta(N+\gamma)}{\beta(N)}\right)
\left(\frac{\beta(N+2\gamma)}{\beta(N+\gamma)}\right)$ is infinite, it follows that $\limsup_{m\rightarrow\infty}\frac{\beta(m+\gamma)}{\beta(m)}\,=\,\infty$.
This proves the theorem.
\hfill  $\Box$

\begin{remark}
   \label{rem-whyfail}
It is not immediately obvious which hypothesis of the original Ratio Limit Theorem \ref{thm-rlt} is false for
the sets of clusters $A^o[N,\leq g(N)]$ defined in Theorem \ref{thm-RLTfail}, if we use the 
patterns $U$ and $V$ of Figure \ref{fig-patternUVsaw} in Axiom (CA5\,$'$). 
(Actually, here $C_N^*$ would be $A^o[2N+X,\leq g(2N+X)]$ with $X\in \{0,1\}$.)
The issue is (CA5$'$)(i).  
Choose $n$ so that $g(n-2)<g(n)$.
Consider a cluster $G\in A^o[n,\leq g(n)]$ with exactly $g(n)$ branch points.  
Now suppose $V+\vec{x}$  occurs in $G$.  The result of changing this $V$ to a $U$ is
$\widehat{G}=G[V+\vec{x}\mapsto U+\vec{x}]$.  
Then $\widehat{G}$ has $n-2$ sites but the number of  branch points still equals $g(n)$.
Thus $\widehat{G}\not\in A^o[n-2,\leq g(n-2)]$, so $\widehat{G}$ is not a cluster  for the purpose of this example.
This violates (CA5\,$'$)(i).
\end{remark}


\section*{Acknowledgments}
This research  was supported in part by a Discovery Grant to NM and an Undergraduate Summer Research Award to JP, both from the Natural Sciences and Engineering Research Council of Canada. 



\begin{thebibliography}{}

\bibitem{AtMa}   {\sc M. Atapour and N. Madras}, On the number of entangled clusters,
\emph{J. Stat.\ Phys.}  139 (2010), 1--26.

\bibitem{Ba25}  {\sc  G. Barequet, N. Keren, N. Madras, J. Peters, and A. Rivkin}, On $t$-fold 
totally concave polyominoes, preprint (2025).   https://hdl.handle.net/10315/43192


\bibitem{Clis}  {\sc N. Clisby},  
Endless self-avoiding walks, 
\emph{J. Phys.\ A:  Math.\ Theor.}
46 (2013), 235001.

\bibitem{Du89}  {\sc B. Duplantier},
Statistical mechanics of polymer networks of any topology,
\emph{J. Statist.\ Phys.} 54 (1989), 581--680.



\bibitem{Flo} {\sc P.J. Flory}, 
\emph{Principles of Polymer Chemistry.}
Cornell University Press, Ithaca NY (1953).


\bibitem{Ga84}
{\sc D.S. Gaunt, J.E.G. Lipson, G.M. Torrie, S.G. Whittington, and M.K. Wilkinson},
Lattice statistics of branched polymers with specified topologies,
\emph{J. Phys.\ A:  Math.\ Gen.} 17 (1984), 2843--2858.

\bibitem{deG}  {\sc P.-G. de Gennes}, 
\emph{Scaling Concepts in Polymer Physics.}
Cornell University Press, Ithaca NY (1979).



\bibitem{GW77}
{\sc Jack E. Graver and Mark E. Watkins},
\emph{Combinatorics with Emphasis on the Theory of Graphs, Chapter 3: Multigraphs.}
Graduate Texts in Mathematics vol. 54, 
Springer Verlag (1977). 

\bibitem{Gri}
{\sc G. Grimmett},
\emph{Probability on Graphs:  Random Processes on Graphs and Lattices},
Second edition.  Cambridge University Press, Cambridge (2018).


\bibitem{GrHo}  {\sc G.R. Grimmett and A.E. Holroyd}, Entanglement in percolation,
\emph{Proc.\ Lond.\ Math.\ Soc.} 81, (2000), 485--512.



\bibitem{HW} {\sc J.M. Hammersley and S.G. Whittington}, Self-avoiding walks in wedges,
\emph{J. Phys.\ A:  Math.\ Gen.}
18~(1985), 101--111.

\bibitem{HS}   {\sc T. Hara and G. Slade}, 
Self-avoiding walk in five or more dimensions, I. The critical behaviour,
\emph{Commun.\ Math.\ Phys.}  147 (1992), 101--136.

\bibitem{Ho04}  {\sc M. Holmes, A.A. J\'{a}rai, A. Sakai, and G. Slade},
High-dimensional graphical networks self-avoiding walks,
\emph{Canad.\ J. Math.} 56 (2004), 77--114.

\bibitem{JS07}   {\sc E.W. James and C.E. Soteros},
New pattern theorems for square lattice self-avoiding walks and self-avoiding polygons,
\emph{J. Phys.\ A:  Math.\ Theor.} 40 (2007), 8261--8634. 



\bibitem{JvR}
{\sc E.J. Janse van Rensburg},
\emph{The Statistical Mechanics of Interacting Walks, Polygons, Animals, and Vesicles,}
Second Edition.  Oxford University Press, Oxford (2015).


\bibitem{K63}
{\sc H. Kesten},
On the number of self-avoiding walks,
\emph{J. Math. Phys.},
4~(1963), 960--969.

\bibitem{LW83}
{\sc J.E.G. Lipson and S.G. Whittington},
Lattice trees with a restricted number of branch
points,
\emph{J. Phys. A: Math. Gen.},
16~(1983), 3119--3125.

\bibitem{Ma99}
{\sc N. Madras},
A pattern theorem for lattice clusters,
\emph{Annals of Combinatorics},
3~(1999), 357--384.

\bibitem{Ma23}
{\sc N. Madras},
Adsorption of lattice polymers with quenched topologies,
\emph{J. Statist.\ Phys.},
190 (2023), article 7.

\bibitem{MS}
{\sc N. Madras and G. Slade},
\emph{The Self-Avoiding Walk.}
Birkh\"{a}user, Boston (1993). 

\bibitem{So92}  {\sc C.E. Soteros},
Adsorption of uniform lattice animals with specified topology,
\emph{J. Phys.\ A:  Math.\ Gen} 25 (1992), 3153--3173.

\bibitem{SSW92}
{\sc Chris Soteros, De Witt Lee Sumners, and S.G. Whittington},
Entanglement complexity of graphs in Z3,
\emph{Math. Proc. Camb. Philos. Soc. } 111 (1992), 70--91.

\bibitem{Tre}   {\sc L.R.G. Treloar},
\emph{Introduction to Polymer Science.}
Springer-Verlag, New York (1970).


\bibitem{V81}
{\sc L.G. Valiant},
Universality considerations in VLSI circuits,
\emph{IEEE Transactions on Computers}~30 (1981), 135--140.

\bibitem{Van}
{\sc C. Vanderzande}, 
\emph{Lattice Models of Polymers.}
Cambridge University Press, Cambridge (1998).


\end{thebibliography}
\end{document}